\documentclass[aps,prd,reprint,groupedaddress,showkeys,nofootinbib,amsfonts]{revtex4-2}
\usepackage[utf8]{inputenc}
\usepackage[english]{babel}

\usepackage{amsmath}
\usepackage{amsfonts}
\usepackage{amssymb}
\usepackage{mathrsfs}
\usepackage{orcidlink}
\usepackage{shuffle} 

\usepackage{units}

\usepackage{graphicx}
\usepackage{hyperref}
\hypersetup{ hidelinks}
\AtBeginDocument{}

\AtBeginDocument{}

\usepackage{xcolor}

\newcommand{\dx}{\mathrm{d}}
\newcommand{\CF}{C_{\mathrm{F}}}
\newcommand{\CA}{C_{\mathrm{A}}}
\newcommand{\Cnew}{b_0}
\newcommand{\NC}{N_\mathrm{C}}
\newcommand{\NF}{N_{\mathrm{f}}}
\newcommand{\as}{\alpha_s}
\newcommand{\qbar}{\bar{q}}
\newcommand{\xhat}{\hat{x}}
\newcommand{\zhat}{\hat{z}}
\newcommand{\tauhat}{\hat{\tau}}
\newcommand{\muF}{\mu_\mathrm{F}}
\newcommand{\muA}{\mu_\mathrm{A}}
\newcommand{\muR}{\mu_\mathrm{R}}
\newcommand{\plusdistZero}[1]{\left( \frac{1}{1-#1} \right)_{\!+}}
\newcommand{\plusdistOne}[1]{\left( \frac{\ln(1-#1)}{1-#1} \right)_{\!+}}
\newcommand{\plusdist}[2]{\left( \frac{\ln^{#1}(1-#2)}{1-#2} \right)_{\!+}}
\newcommand{\lmuA}{\ln\frac{\muA^2}{Q^2}}
\newcommand{\lmuF}{\ln\frac{\muF^2}{Q^2}}
\newcommand{\lt}{L_{\tauhat}}
\newcommand{\lmu}{l_{\mu}}
\newcommand{\Li}[2]{\mathrm{Li}_{#1}\!\left(#2\right)}
\newcommand{\svp}{\mathcal{L}}
\newcommand{\iz}{\mathrm{i}0}

\newcommand{\nn}{\nonumber}

\begin{document}
\title{Linking hadronic structure and formation: \\ An inclusive version of semi-inclusive deep-inelastic scattering}
\author{Juliane Haug\,\orcidlink{0009-0008-3076-1122}}
\email[Contact author: ]{juliane-clara-celine.haug@uni-tuebingen.de}
\author{Werner Vogelsang\,\orcidlink{0000-0002-4003-3099}}
\email[Contact author: ]{werner.vogelsang@uni-tuebingen.de}
\affiliation{Institut f\"ur Theoretische Physik, Universit\"at T\"ubingen, \\
Auf der Morgenstelle 14, D-72076 T\"ubingen, Germany}
\date{December 21, 2026}
\begin{abstract}
    The Drell-Yan process, double-inclusive $e^+e^-$ annihilation, and semi-inclusive deep-inelastic scattering (SIDIS) all share the basic leading-order process $q \overline{q} \rightarrow \gamma^*$ or its crossed versions.
    For Drell-Yan and double-inclusive annihilation, formulating the most inclusive observable with the least restrictive kinematics is straightforward.
    Analogous considerations for SIDIS motivate studies of the cross section differential in the product of the Bjorken variable and the fragmentation variable.
	Like fully inclusive deep-inelastic scattering (DIS), this cross section depends on a single hadronic scaling variable, but unlike DIS it is simultaneously sensitive to parton distribution functions and fragmentation functions. 
	We therefore refer to the structure functions arising in this context as {\it hadronizing structure functions}.
    The observable we consider also brings out remarkable structural similarities between SIDIS and its crossed analogs.
    Using the full next-to-next-to-leading order (NNLO) QCD calculations for standard SIDIS available in the literature, we derive the NNLO corrections also for our more inclusive variant, both for the unpolarized and the longitudinally polarized case.
    We use our results to obtain phenomenological predictions for the future Electron-Ion Collider. 
\end{abstract}
\maketitle
	
\section{Introduction}
\begin{figure}
    \centering
    \includegraphics[width=0.5\textwidth]{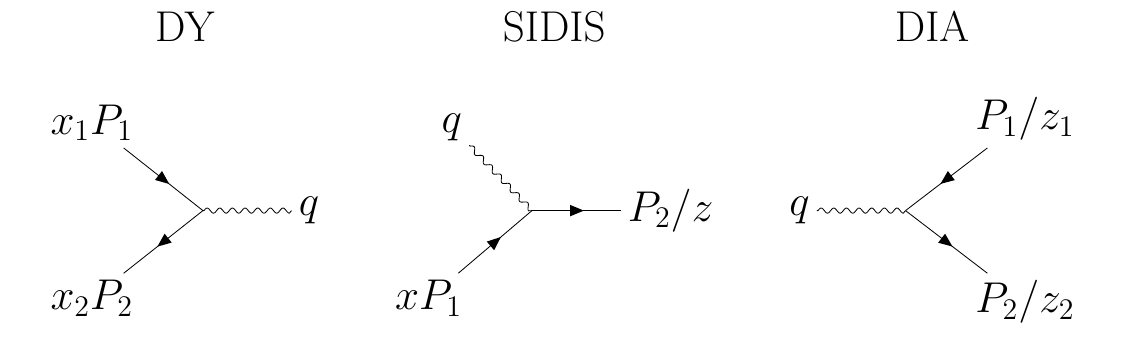}
    \caption{The leading-order partonic reaction $q \overline{q} \rightarrow \gamma^*$ and its crossed versions characterize the Drell-Yan process, semi-inclusive deep-inelastic scattering, and double-inclusive lepton annihilation.
    $P_{1,2}$ are the momenta of the respective hadrons $H_{1,2}$ and $q$ is the momentum of the virtual photon.
    The variables $x_i$ and $z_i$ denote the Born-level momentum fractions, also known as scaling variables.}
    \label{fig:BornLevel_DY_DIA_SIDIS}
\end{figure}

The Drell-Yan (DY) process $H_1 H_2 \rightarrow l^+ l^- X$, semi-inclusive deep-inelastic scattering (SIDIS) $l H_1 \rightarrow l H_2 X$, and double-inclusive lepton annihilation (DIA) $l^+l^- \rightarrow H_1 H_2 X$ are all characterized by the leading order (LO) partonic reaction $q \overline{q} \rightarrow \gamma^*$ or its crossed versions, as sketched in Fig.~\ref{fig:BornLevel_DY_DIA_SIDIS}.

The most inclusive observable with the least restrictive kinematics for the DY process is the usual ``total" cross section differential only in the variable 
    \begin{align}
        \tau_{\mathrm{DY}} \,\equiv\, \frac{Q^2}{(P_1+P_2)^2} \,,
        \label{eq:Def_tau_DY}
    \end{align}
where $Q^2=q^2$ is the squared invariant mass of the final-state lepton pair and $P_{1,2}$ are the momenta of the initial hadrons.
The cross section differential in $\tau_{\mathrm{DY}}$ is equivalent to the one differential in $Q^2$, which was considered in Refs.~\cite{Altarelli:1979ub, Hamberg:1990np, Duhr:2020seh} to various perturbative orders.
The corresponding variable for DIA, where the initial-state hadrons and final-state leptons are crossed compared to DY, follows via $\tau_{\mathrm{DIA}} \leftrightarrow 1/\tau_{\mathrm{DY}}$,
    \begin{align}\label{eq:tau_DIA}
        \tau_{\mathrm{DIA}} \,&\equiv\, \frac{(P_1+P_2)^2}{Q^2} \,.
    \end{align}
    
\begin{figure}
	\centering
	\includegraphics[width=0.9\columnwidth]{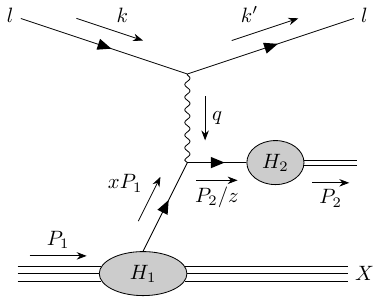}
	\caption{Sketch of SIDIS $l(k)\, H_1(P_1)\, \rightarrow l(k')\, H_2(P_2) \,+\, X$ in the parton model.
	The leptons are denoted by $l$, $H_1$ is the incoming hadron, $H_2$ is the identified final-state hadron, and $X$ is the unobserved remnant.
	As usual, $x$ is the Bjorken variable while $z$ is the fragmentation variable.
	Radiative corrections are not depicted.}
	\label{fig: SIDIS kinematics}
\end{figure}

A corresponding variable $\tau_{\mathrm{SIDIS}}$ for SIDIS was proposed in Ref.~\cite{Sterman:2006hu} in the context of ``crossed threshold resummation''. 
To define this variable, one first considers the three processes in a less inclusive setting where
they each have two scaling variables, one associated with either of the participating hadrons:
    \begin{align}
        \text{DY:}&  &x_1 \,&\equiv\, \frac{Q^2}{2 P_1\cdot q} \,, & x_2 \,&\equiv\, \frac{P_1\cdot q}{P_1 \cdot P_2} \,,
        \label{eq:DY_scaling_variables}
                \\[1mm]
        \text{DIA:}& &z_1 \,&\equiv\, \frac{2 P_1\cdot q}{Q^2} \,, & z_2 \,&\equiv\, \frac{P_1\cdot P_2}{P_1\cdot q} \,,
        \label{eq:DIA_scaling_variables}
        \\[1mm]
        \text{SIDIS:}& &x \,&\equiv\, \frac{Q^2}{2 P_1\cdot q}\,, & z\,&\equiv\, \frac{P_1\cdot P_2}{P_1\cdot q} \,.
        \label{eq:SIDIS_scaling_variables}
    \end{align}
For DY, the two variables $x_1,x_2$ are related to $Q^2$ and to the rapidity of the lepton pair. 
For DIA and SIDIS, the variables correspond to the standard definitions introduced in Ref.~\cite{Altarelli:1979kv}.
Of course, for SIDIS $Q^2 \equiv -q^2$.
As one can see, the scaling variables for SIDIS and DY are related by $x_2 \leftrightarrow 1/z,x_1 \leftrightarrow x$, while for SIDIS and DIA we have $x \leftrightarrow 1/z_1, z \leftrightarrow z_2$.
A sketch of SIDIS in the parton model with the Bjorken variable $x$ and the fragmentation variable $z$ is shown in Fig.~\ref{fig: SIDIS kinematics}.

Neglecting hadron masses the $\tau$-variables for DY and DIA in Eqs.~\eqref{eq:Def_tau_DY} and \eqref{eq:tau_DIA} can be written as
    \begin{align}
        \tau_{\mathrm{DY}} \,&=\, x_1 x_2 \,=\, \left(\frac{Q^2}{2 P_1\cdot q}\right) \left( \frac{P_1\cdot q}{P_1 \cdot P_2} \right) ,
        \\[1mm]
        \tau_{\mathrm{DIA}} \,&=\, z_1 z_2 \,=\, \left(\frac{2q\cdot P_1}{Q^2}\right) \left( \frac{P_1\cdot P_2}{P_1\cdot q} \right).
    \end{align}
This motivates defining a $\tau$-variable for SIDIS as~\cite{Sterman:2006hu} 
    \begin{align}
         \tau_{\mathrm{SIDIS}} \,&\equiv\, x z \,=\, \left(\frac{Q^2}{2q\cdot P_1}\right) \left( \frac{P_1\cdot P_2}{P_1\cdot q} \right) .
    \end{align}

As was shown in Ref.~\cite{Sterman:2006hu}, near partonic threshold the cross sections differential in the respective variables $\tau$ for DY, SIDIS, and DIA share a common structure.
This ``crossed'' threshold resummation framework was later adapted and used to derive NNLO (and beyond) approximations for the SIDIS partonic cross sections~\cite{Anderle:2012rq, Anderle:2013lka,Abele:2021nyo,Abele:2022wuy}. 

In the present work, we calculate SIDIS differential in $\tau_{\mathrm{SIDIS}}$ (which henceforth we will for simplicity just denote by $\tau$) up to and including next-to-next-to-leading order (NNLO), that is $\mathcal{O}(\as^2)$.
Just as in fully inclusive deep-inelastic scattering (DIS), the $\tau$-dependent SIDIS cross section is differential in one hadronic variable, yet unlike DIS it is sensitive to fragmentation.
Observing different outgoing hadron species allows for separation of the initial flavors \cite{Aschenauer:2019kzf, ParticleDataGroup:2024cfk}.
Data for ``standard'' SIDIS were for example used to constrain fragmentation functions (FFs) and (polarized) parton distribution functions (PDFs) in Refs.~\cite{Leader:2015hna, Anderle:2016czy, deFlorian:2017lwf, Ethier:2017zbq, Bertone:2018ecm, Moffat:2021dji,Bertone:2024taw, Borsa:2024mss}.
A quantitative assessment of the impact SIDIS data from the Electron-Ion Collider (EIC) coming up at Brookhaven National Laboratory \cite{AbdulKhalek:2021gbh} will have on the determination of PDFs and FFs found that significant reductions in uncertainties can be achieved \cite{Aschenauer:2019kzf}. We expect our more inclusive variant in terms of $\tau$ to share many of the phenomenological properties of standard SIDIS, but with a new theoretical angle. 

We will consider both unpolarized and longitudinally polarized incoming particles.
To obtain the SIDIS cross section differential in $\tau$, we integrate the usual cross section differential in $x$ and $z$ while fixing $\tau$:
    \begin{align}
        \frac{\dx^2(\Delta)\sigma}{\dx \tau\, \dx Q^2} \,=\, \int_0^1\!\dx x \int_0^1\!\dx z\; \delta\!\left(\tau- x z \right) \frac{\dx^3(\Delta) \sigma}{\dx x\, \dx z \, \dx Q^2} \,.
        \label{eq: dsigma_tau from dsigma_dx_dz}
    \end{align}
The SIDIS cross section differential in $x$ and $z$ was extensively studied in the literature \cite{Altarelli:1979kv,Furmanski:1981cw,deFlorian:1997zj,Cacciari:2001cw,Daleo:2003xg,Daleo:2003jf,Anderle:2012rq,Anderle:2013lka,Anderle:2016kwa,Abele:2021nyo,Abele:2022wuy}, with the full NNLO results only becoming available in recent years \cite{Goyal:2023zdi,Bonino:2024qbh,Bonino:2024wgg,Goyal:2024tmo,Goyal:2024emo}.
For our calculation, we will use the results up to NNLO found in Refs.~\cite{Bonino:2024qbh, Bonino:2024wgg}.
    
The usual SIDIS cross section is typically decomposed into structure functions encoding hadronic structure. We do the same for
SIDIS differential in $\tau$, but we find that there are three independent unpolarized and two polarized structure functions, 
in contrast to the two unpolarized and the single polarized structure functions for the commonly considered SIDIS cross section differential in $x$ and $z$.
The reason for this larger number of structure functions is that for a given center-of-momentum energy squared $s \equiv (P_1 +k)^2 \approx 2 P_1\cdot k$ and fixed $Q^2$ and $\tau$ 
we have
\begin{align}\label{eq:yzrel}
        y \,&=\, \frac{Q^2}{xs}  , \nn \\[1mm]
        z \,&=\, \frac{\tau}{x},
\end{align}
where $y\equiv (P_1\cdot q)/(P_1\cdot k)$ is the leptonic variable. As a result, $y$ will vary in the course of the integration specified in
Eq.~\eqref{eq: dsigma_tau from dsigma_dx_dz}. As we will show in Sec.~\ref{sec:SIDIS cross section and structure functions in tau}, 
the structure functions arise thanks to the various $y$-dependent terms in the cross section. 
We will refer to the structure functions appearing in the SIDIS cross section differential in $\tau$ as {\it hadronizing structure functions} (HSFs) since they encode hadronic 
structure along with fragmentation, all in terms of a single scaling variable. We will derive factorization formulas for the HSFs, which convolute the partonic coefficient 
functions with a convolution of the initial hadron PDF and the final hadron FF, reminiscent of the parton luminosities appearing in the DY cross section differential only in $\tau_{\mathrm{DY}}$.

While a plethora of experimental data is available for unpolarized and longitudinally polarized SIDIS differential in $x$ and $z$ \cite{ EuropeanMuon:1991sne, SpinMuon:1997yns, HERMES:2004zsh, CLAS:2008nzy, COMPASS:2009kiy, COMPASS:2010hwr, HERMES:2012uyd, COMPASS:2013bfs, COMPASS:2016xvm, COMPASS:2016crr, JeffersonLabHallA:2016ctn, CLAS:2017yrm, HERMES:2018awh, Bhatt:2024prq, COMPASS:2024gje, HallCSIDIS:2025plr, COMPASS:2025bfn},
the binning of these data in $x$ and $z$ and missing endpoints prevent a straightforward extraction of data for SIDIS differential in $\tau$ from the available experiments.
However, it should be possible in principle to re-analyze existing recorded data in terms of $\tau$. Furthermore, 
SIDIS will be one of the key measurements at the future EIC.
In view of the studies of SIDIS in terms of $x$ and $z$ at the EIC mentioned above, it should also be fairly straightforward to measure the SIDIS cross section differential in $\tau$ at the EIC.
Although the present work focuses on SIDIS via photon exchange, one could readily extend it to the cases of neutral- and charged-current SIDIS also relevant at the EIC, 
where a $Z$ or $W^{\pm}$ boson is exchanged instead of the virtual photon \cite{Bonino:2025qta,Bonino:2025bqa,Goyal:2026ccx}.\\

The remainder of this article is organized as follows.
In Sec.~\ref{sec:SIDIS cross section and structure functions in tau}, we discuss the derivation of the HSFs, starting from the literature results differential in the conventional variables $x$ and $z$.
Full results for the LO and next-to-leading order (NLO) coefficient functions are given in Sec.~\ref{sec:Results}.
There, we also give NNLO results near threshold ($\tauhat \rightarrow 1$, where $\tauhat$ is the partonic version of $\tau$) with factorization and renormalization scales set equal.
The complete NNLO results are given in \texttt{Mathematica}-readable ancillary files attached to the \texttt{arXiv} submission of this article.
In Sec.~\ref{sec:Phenomenological studies}, we use these complete results to obtain phenomenological predictions for the future EIC, before concluding in Sec.~\ref{sec:Conclusion}.
Details on dealing with delta and plus distributions are collected in the \hyperref[app:Dealing with distributions]{Appendix}.

\section{SIDIS cross section and structure functions in $\boldsymbol{\tau}$}
\label{sec:SIDIS cross section and structure functions in tau}
We consider SIDIS $l(S_l)\, H_1(S_1) \, \rightarrow l\, H_2\, +\, X$  for both unpolarized and longitudinally polarized incoming particles, where $S_i$ is the longitudinal spin projection of the respective particle.
The spin-averaged, unpolarized cross section is given by
    \begin{align}
        \dx\sigma \,=\, \frac{1}{4} \sum_{S_l,\, S_1} \dx\sigma_{S_l,\, S_1} \,,
    \end{align}
and the spin-dependent longitudinally polarized one is defined by
    \begin{align}
        \dx\Delta\sigma \,=\, \frac{1}{2}  \left( \dx\sigma_{++} \,-\, \dx\sigma_{+-}\right) ,
    \end{align}
where we have used that parity is conserved for single-photon-exchange and used the short-hand
notation $\pm\pm\leftrightarrow S_l=\pm 1/2,\, S_1 = \pm 1/2$.

The remainder of this section outlines our calculation of the structure functions in $\tau$ from the literature results differential in the usual SIDIS variables $x$ and $z$.
Note that we will mainly follow the notation of Refs.~\cite{Bonino:2024qbh, Bonino:2024wgg}, whose results we use for our calculation.\\

The usual unpolarized SIDIS cross section differential in $x$ and $z$, as well as $Q^2$, is given by
	\begin{align}
		\frac{\dx^3 \sigma}{\dx x\, \dx z\, \dx Q^2} \,=\, \frac{4\pi \alpha^2}{Q^4} &\left[ \frac{1+(1-y)^2}{2} \mathcal{F}_T(x,z,Q^2) \right.
		\nonumber \\
		&\left. \vphantom{\frac{1+(1-y)^2}{2}} \,+\, (1-y) \mathcal{F}_L(x,z,Q^2) \right] ,
		\label{eq: d sigma dx dz}
	\end{align}
where $\alpha$ is the fine structure constant and 
    \begin{align}
        y \,\equiv\, \frac{P_1\cdot q}{P_1\cdot k} \,.
    \end{align}
The transverse and longitudinal structure functions $\mathcal{F}_{T,L}$ follow from the convolution of the PDF $f_p^{H_1}$ for a parton $p$ inside the hadron $H_1$ and the FF $D_{p'}^{H_2}$ for a parton $p'$ fragmenting into the hadron $H_2$ with the coefficient functions $\mathcal{C}_{p'p}^{i}$  for the parton-level transition $p \rightarrow p'$,
	\begin{align}
		\mathcal{F}_i(x,z,Q^2) \,=\, \sum_{p,p'} \int_x^1 \frac{\dx \xhat}{\xhat} \int_z^1 \frac{\dx \zhat}{\zhat}\, f_p^{H_1}\!\left(\frac{x}{\xhat}, \muF^2 \right)
		\nonumber \\
		\times D_{p'}^{H_2}\!\left(\frac{z}{\zhat}, \muA^2\right) 
		 \mathcal{C}_{p'p}^{i}\!\left(\xhat,\zhat, Q^2,\muF^2,\muA^2,\muR^2 \right) .
		\label{eq: factorization F(x,z)}
	\end{align}
Here, $i = T,L$ and $\muF$ ($\muA$) is the initial-state (final-state) factorization scale, while $\muR$ is the renormalization scale.

The analogous differential cross section for longitudinally polarized incoming leptons and hadrons producing an unpolarized hadron is parametrized by a single polarized structure function $g_1$,
	\begin{align}
		\frac{\dx^3\, \Delta \sigma}{\dx x\, \dx z\, \dx Q^2} \,=\, \frac{4\pi\alpha^2}{Q^4}\, y(2-y)\, g_1\!\left(x,z,Q^2\right) .
	\end{align}
The corresponding factorization formula reads
	\begin{align}
		2\, g_1\!\left(x,z,Q^2\right) =\, \sum_{p,p'} \int_x^1 \frac{\dx \xhat}{\xhat} \int_z^1 \frac{\dx \zhat}{\zhat}\, \Delta f_p^{H_1}\!\left(\frac{x}{\xhat}, \muF^2 \right)
		\nonumber
		\\
		\times D_{p'}^{H_2}\!\left(\frac{z}{\zhat}, \muA^2\right) 
		\mathcal{C}_{p'p}^{\Delta}\!\left(\xhat,\zhat, Q^2,\muF^2,\muA^2,\muR^2\right) .
		\label{eq: factorization G_1(x,z)} 
	\end{align}
Note that both this factorization formula and the unpolarized Eq.~\eqref{eq: factorization F(x,z)} hold up to power-suppressed corrections.

The coefficient functions encoding the hard scattering part of the partonic process can be computed in perturbative quantum chromodynamics (QCD), with their perturbative expansion in the strong coupling given by
	\begin{align}
		\mathcal{C}_{p'p}^{i} \,=\,& \mathfrak{C}_{p'p}^{i,(0)} \,+\, \frac{\as(\muR^2)}{2\pi} \mathfrak{C}_{p'p}^{i, (1)} \,+\, \left(\frac{\as(\muR^2)}{2\pi}\right)^2 \mathfrak{C}_{p'p}^{i, (2)}
		\nonumber
		\\
		&+\, \mathcal{O}(\as^3) \,,
		\label{eq: pertubative expansion C}
	\end{align}
where $i = T,L, \Delta$.
The coefficient functions appearing up to NNLO, that is $\mathcal{O}(\as^2)$, can be decomposed according to their electromagnetic charge dependence,
	\begin{align}
		\mathfrak{C}_{qq}^{i,(n)} \,&=\, \mathfrak{C}_{\qbar\qbar}^{i,(n)} \,=\, e_q^2\, C_{qq,\mathrm{NS}}^{i,(n)} \,+\, \Bigg( \sum_j e_{q_j}^2 \Bigg) C_{qq,\mathrm{PS}}^{i,(n)} \,,
		\nonumber \\
		\mathfrak{C}_{\qbar q}^{i,(n)} \,&=\, \mathfrak{C}_{q \qbar}^{i,(n)} \,=\, e_q^2\, C_{\qbar q}^{i,(n)} \,,
		\nonumber \\
		\mathfrak{C}_{q'q}^{i,(n)} \,&=\, \mathfrak{C}_{\qbar' \qbar}^{i,(n)} \,=\, e_q^2\, C_{q'q,1}^{i,(n)} \,+\, e_{q'}^2\, C_{q'q,2}^{i,(n)} \,+\, e_q e_{q'}\, C_{q'q,3}^{i,(n)} \,,
		\nonumber \\
		\mathfrak{C}_{\qbar'q}^{i,(n)} \,&=\, \mathfrak{C}_{q'\qbar}^{i,(n)} \,=\,  e_q^2\, C_{q' q,1}^{i,(n)} \,+\, e_{q'}^2\, C_{q'q,2}^{i,(n)} \,-\, e_q e_{q'}\, C_{q'q,3}^{i,(n)} \,,
		\nonumber \\
		\mathfrak{C}_{gq}^{i,(n)} \,&=\, \mathfrak{C}_{g\qbar}^{i,(n)} \,=\, e_q^2\, C_{gq}^{i,(n)} \,, 
		\nonumber \\
		\mathfrak{C}_{qg}^{i,(n)} \,&=\, \mathfrak{C}_{\qbar g}^{i,(n)} \,=\, e_q^2\, C_{qg}^{i,(n)} \,,
		\nonumber \\
		\mathfrak{C}_{gg}^{i,(n)} \,&=\, \Bigg( \sum_j e_{q_j}^2 \Bigg) C_{gg}^{i,(n)} \,.
		\label{eq: C2 naming convention}
	\end{align}
Here, $q'\; (\qbar')$ indicates a quark (antiquark) of flavor different from $q$, while $e_q\; (e_{q'}$) is the electromagnetic charge carried by the respective quark, in units of the positive elementary charge $e$.
The summations run over active quark flavors $j$, and the subscript NS (PS) in the $qq$-channel denotes the non-singlet (pure-singlet) component.
At LO, only $C_{qq,\mathrm{NS}}^{i,(0)}$ is non-vanishing, while starting from NLO $C_{gq}^{i,(1)}$ and  $C_{qg}^{i,(1)}$ also differ from zero.\\

To calculate the cross sections differential in $\tau$, we integrate the $x,z$-dependent cross sections while fixing $\tau$, as in Eq.~\eqref{eq: dsigma_tau from dsigma_dx_dz}.
From Eq.~\eqref{eq:yzrel} and the conditions $y\leq 1, z\leq 1$ we find $x\geq \max(\tau,Q^2/s)$. For this study we select 
    \begin{align}\label{eq:taurange}
        \tau \geq \frac{Q^2}{s}\,,
    \end{align}
which avoids an additional dependence of the HSFs on the center-of-momentum energy $s$. 

The unpolarized cross section differential in $\tau$ is obtained by explicitly inserting $y = Q^2 /(xs)$ in Eq.~\eqref{eq: d sigma dx dz} before integrating as discussed, 
	\begin{align}
		\frac{\dx^2\sigma}{\dx \tau\, \dx Q^2} \,=\, &\frac{4\pi \alpha^2}{Q^4} \left[ \mathcal{F}_0\!\left(\tau,Q^2\right) \,-\, \frac{Q^2}{s} \mathcal{F}_1\!\left(\tau,Q^2\right) \right.
		\nonumber
		\\
		& \left. \,+ \frac{1}{2} \left(\frac{Q^2}{s}\right)^2 \mathcal{F}_2\!\left(\tau,Q^2\right)  \right] .
		\label{eq: d sigma dtau}
	\end{align}
The three new $\tau$-dependent structure functions, our HSFs, were labeled by their accompanying powers of $Q^2/s$ and are given by
	\begin{align}\label{eq:Fdef}
		\mathcal{F}_0(\tau, Q^2) \,\equiv\, &\int_0^1\!\dx x \int_0^1\!\dx z\; \delta\!\left(\tau- x z \right)
		\nonumber \\
		 &\times \left[\mathcal{F}_{L}(x,z,Q^2) + \mathcal{F}_{T}(x,z,Q^2)  \right] ,
		\\
		\mathcal{F}_1(\tau, Q^2) \,\equiv\, &\int_0^1\!\dx x \int_0^1\!\dx z\; \delta\!\left(\tau- x z \right)
		\nonumber \\
		&\times\, \frac{\mathcal{F}_{L}(x,z,Q^2) + \mathcal{F}_{T}(x,z,Q^2)}{x} \,,
		\\
		\mathcal{F}_2(\tau, Q^2) \,\equiv\, &\int_0^1\!\dx x \int_0^1\!\dx z\; \delta\!\left(\tau- x z \right) \frac{\mathcal{F}_{T}(x,z,Q^2)}{x^2} \,,
	\end{align}
with the powers of $x$ in the integrand arising from the explicit $x$-dependence of $y$ mentioned above.

Plugging the factorization formula Eq.~\eqref{eq: factorization F(x,z)} into these expressions and interchanging the $x,z$ with the $\xhat,\zhat$ integrals before substituting $x \rightarrow \xi = x/\xhat$ as well as $z \rightarrow \tauhat = (\tau\zhat)/(z \xi)$, and subsequently switching the $\xi$ and $\tauhat$ integrals, we find the following factorization formula for our HSFs, where $i=0,1,2$,
		\begin{align}
		\!\mathcal{F}_i(\tau,Q^2) \,=\, & \sum_{p,p'} \int_{\tau}^1 \frac{\dx \tauhat}{\tauhat}\, \mathcal{C}^i_{p'p}\!\left(\tauhat, Q^2, \muF^2, \muA^2, \muR^2 \right) 
		\nonumber
		\\
		&\times \int_{\tau/\tauhat}^1 \frac{\dx \xi}{\xi} \, \frac{f_p^{H_1}\!\left(\xi, \muF^2 \right)}{\xi^i}
		D_{p'}^{H_2}\!\left(\frac{\tau}{\tauhat\, \xi}, \muA^2\right) .
		\label{eq: factorization F(tau)}
	\end{align}
With the general convolution
    \begin{align}
        f \otimes g (x) \equiv \int_x^1\frac{\dx\xi}{\xi} f(\xi) g(x/\xi)
    \end{align}
and suppressing additional arguments, Eq.~\eqref{eq: factorization F(tau)} schematically reads
	\begin{align}
		\mathcal{F}_i(\tau) \,=\, \sum_{p,p'}\, \mathcal{C}^i_{p'p} \otimes \left(\frac{f_p^{H_1}}{\xi^{i}} \otimes D_{p'}^{H_2} \right) \!(\tau) \,.
	\end{align}
The convolution of PDF and FF appearing here is reminiscent of the \textit{parton luminosities} $f_p^{H_1} \otimes f_{p'}^{H_2}$ appearing in the usual Drell-Yan cross section differential only in the variable $\tau_{\mathrm{DY}}$ defined in Eq.~\eqref{eq:Def_tau_DY}.
The variable $\xi$ in Eq.~\eqref{eq: factorization F(tau)} is the momentum fraction of the parent hadron $H_1$ carried by the parton $p$, while $\zeta\equiv\tau/( \tauhat \xi)$ 
is the momentum fraction of the outgoing parton carried by hadron $H_2$. Also, $\tauhat$ is the partonic version of $\tau$.

In accordance with Eq.~\eqref{eq:Fdef}, the SIDIS coefficient functions differential in $\tauhat$ are calculated from those differential in $\xhat$ and $\zhat$ via integration:
	\begin{align}
		\mathcal{C}_{p'p}^{0}\!\left(\tauhat\right)  = &\int_0^1\! \dx \xhat \! \int_0^1\!\dx \zhat\; \delta(\tauhat - \xhat\, \zhat) \left[ \mathcal{C}_{p'p}^{L} + \mathcal{C}_{p'p}^{T}\right]\!\left(\xhat,\zhat\right) ,
		\label{eq: C0(tau) from C(x,z)}
		\\
		\mathcal{C}_{p'p}^{1}\!\left(\tauhat\right)  = &\int_0^1\!\dx \xhat \!\int_0^1\dx\! \zhat\; \delta(\tauhat - \xhat\, \zhat) \frac{ \left[\mathcal{C}_{p'p}^{L} + \mathcal{C}_{p'p}^{T}\right]\!\left(\xhat,\zhat\right) }{\xhat} ,
		\label{eq: C1(tau) from C(x,z)}
		\\
		\mathcal{C}_{p'p}^{2}\!\left(\tauhat \right)  \,= &\int_0^1\!\dx \xhat \! \int_0^1\dx\! \zhat\; \delta(\tauhat - \xhat\, \zhat)\, 
		\frac{ \mathcal{C}_{p'p}^{T}\!\left(\xhat,\zhat \right) }{\xhat^2}\,,
		\label{eq: C2(tau) from C(x,z)}
	\end{align}
where we have dropped all arguments associated with scales. 
Of course, the $\tau$-dependent coefficients have a perturbative expansion analogous to Eq.~\eqref{eq: pertubative expansion C}.
The superscript labeling the different coefficient functions is not to be confused with the perturbative order.
The latter will always be given in parentheses, as in Eq.~\eqref{eq: pertubative expansion C}.\\

Proceeding analogously to the unpolarized case, we obtain the polarized cross section differential in $\tau$,
	\begin{align}
		\frac{\dx^2\Delta \sigma}{\dx \tau\, \dx Q^2} \,=\, \frac{4\pi \alpha^2}{Q^4} &\left[ \frac{Q^2}{s} \mathcal{G}_1(\tau,Q^2)  \,-\, \frac{1}{2} \left(\frac{Q^2}{s}\right)^{\!\!2} \mathcal{G}_2(\tau,Q^2) \right] .
        \label{eq: d Delta sigma dtau}
	\end{align}
As before, the new $\tau$-dependent structure functions -- the polarized HSFs -- are labeled by the accompanying powers of $Q^2/s$.
They are given by
	\begin{align}
		\mathcal{G}_i(\tau,Q^2) \,\equiv\, \int_0^1\!\dx x \int_0^1\!\dx z\, \delta(\tau - xz) \, \frac{2\, g_1(x,z,Q^2)}{x^i} \,,
	\end{align}
where $i= 1,2$.
Plugging the factorization formula Eq.~\eqref{eq: factorization G_1(x,z)} into this expression and following the same steps as in the unpolarized case, we obtain the factorization formula for the polarized HSFs,
	\begin{align}
		\mathcal{G}_i(\tau,Q^2) \,=\, & \sum_{p,p'} \int_{\tau}^1 \frac{\dx \tauhat}{\tauhat}\, \mathcal{C}^{\Delta, i}_{p'p}\!\left(\tauhat, Q^2, \muF^2, \muA^2, \muR^2 \right) 
		\nonumber \\
		&\int_{\tau/\tauhat}^1 \frac{\dx \xi}{\xi} \, \frac{\Delta f_p^{H_1}\!\left(\xi, \muF^2 \right)}{\xi^i}\, D_{p'}^{H_2}\!\left(\frac{\tau}{\tauhat\, \xi}, \muA^2\right) .
		\label{eq: factorization g(tau)}
	\end{align}
Schematically, this formula reads
	\begin{align}
		\mathcal{G}_i(\tau) \,=\,  \sum_{p,p'}\, \mathcal{C}^{\Delta,i}_{p'p} \otimes \left(\frac{\Delta f_p^{H_1}}{\xi^{i}} \otimes D_{p'}^{H_2} \right)\! (\tau) \,.
	\end{align}
The polarized coefficient functions in $\tauhat$ are calculated from those in $\xhat$, $\zhat$ via integration,
	\begin{align}
		\mathcal{C}_{p'p}^{\Delta,i}(\tauhat) \,= \int_0^1\!\dx\xhat \int_0^1\!\dx\zhat\; \delta(\tauhat-\xhat\zhat)\, \frac{\mathcal{C}_{p'p}^{\Delta}(\xhat,\zhat)}{\xhat^i}\,,
		\label{eq: CDelta(tau) from CDelta(x,z)}
	\end{align}
with additional arguments once more dropped for brevity.\\

We observe that the Mellin moments of $\mathcal{C}^i(\tauhat)$ as defined in Eqs.~\eqref{eq: C0(tau) from C(x,z)}--\eqref{eq: C2(tau) from C(x,z)} and \eqref{eq: CDelta(tau) from CDelta(x,z)} are given by specific double Mellin moments of combinations of the coefficients for standard SIDIS:
    \begin{align}
        \int_0^1\dx\tauhat\, \tauhat^{N-1} \mathcal{C}^i(\tauhat) \,=\, \int_0^1 \dx\xhat\, \xhat^{N-i-1} \int_0^1 \dx \zhat\, \zhat^{N-1}\, \mathcal{C}(\xhat,\zhat) \,,
    \end{align}
where in the unpolarized case $\mathcal{C}$ on the right-hand side denotes the appropriate combination of $\mathcal{C}^T(\xhat,\zhat)$ and $\mathcal{C}^L(\xhat,\zhat)$.
As one can see, one of the moment indices is shifted by $i$, as required by Eqs.~\eqref{eq: C1(tau) from C(x,z)}, \eqref{eq: C2(tau) from C(x,z)}, and \eqref{eq: CDelta(tau) from CDelta(x,z)}.
For $i=0$, the right side gives the diagonal $N=M$ moments.
The double Mellin moments of the SIDIS coefficient functions appearing on the right side are known analytically at NLO \cite{Stratmann:2001pb,Anderle:2012rq}. At NNLO, results in the single-soft limits \cite{Forte:2026tva} and selected fixed integer moments of individual terms \cite{Haug:2025ava} are known.\\

It is important to note that the coefficient functions given in \cite{Bonino:2024qbh, Bonino:2024wgg} contain delta and plus distributions in $\xhat$ and $\zhat$, which require careful treatment upon integration.
How to deal with these distributions when calculating the coefficient functions differential in $\tauhat$ is discussed in the \hyperref[app:Dealing with distributions]{Appendix}, with the resulting replacement rules for distributions collected there in Table \ref{tab:distribution replacement rules}.

Only terms containing distributions in both $\xhat$ and $\zhat$ will yield distributions in $\tauhat$.
Contributions to $\mathcal{C}_{p'p}^{i}(\xhat,\zhat)$ without distributions can be considered as regular functions $f(\xhat,\zhat)$.
Integrating such regular terms according to Eqs.~\eqref{eq: C0(tau) from C(x,z)}--\eqref{eq: C2(tau) from C(x,z)} and \eqref{eq: CDelta(tau) from CDelta(x,z)}, we find that they lead to finite one-fold parametric integrals of the form
	\begin{align}
		&\int_0^1 \frac{\dx\xhat}{\xhat^i} \int_0^1\dx\zhat\; \delta(\tauhat - \xhat\, \zhat)\, f(\xhat,\zhat)
		\nonumber \\
		=\, &\int_{\tauhat}^1 \frac{\dx\xhat}{\xhat^{i+1}}\, f\!\left(\xhat,\zhat = \frac{\tauhat}{\xhat}\right) .
		\label{eq: one-fold parametric integral from nondist terms}
	\end{align}
It is trivial to integrate the only non-vanishing LO coefficients $C_{qq,\mathrm{NS}}^{T,(0)}(\xhat,\zhat) = C_{qq,\mathrm{NS}}^{\Delta,(0)} (\xhat, \zhat) = \delta(1-\xhat) \delta(1-\zhat)$.
While giving rise to some one-fold parametric integrals, the NLO coefficients are also straightforward to integrate analytically.
Intricate parametric integrals appear at NNLO, and a fully analytical integration of the NNLO coefficients is beyond the scope of this work.
Instead, we evaluate these parametric integrals numerically.
Making their large-$\tauhat$ behavior explicit, we decompose both the unpolarized and polarized NNLO coefficients as follows,
	\begin{align}
		&C^{i,(2)}_{p'p}\left(\tauhat, Q^2, \mu^2\right) \,\equiv\, \left[
		\vphantom{\sum_{n=0}^3}
		 C_{p'p}^{\delta,i}\!\left(\frac{\mu^2}{Q^2}\right) \delta(1-\tauhat) \right.
		\nonumber \\
		&+\, \sum_{n=0}^3 C_{p'p}^{+,n,i}\!\left(\frac{\mu^2}{Q^2}\right) \plusdist{n}{\tauhat} 
		\nonumber \\
		& \left. +\, \sum_{n=0}^3 C_{p'p}^{\log,n,i}\!\left(\frac{\mu^2}{Q^2}\right) \log^n(1-\tauhat) \right]
		+\, \mathcal{R}^i_{p'p}\!\left(\tauhat,\frac{\mu^2}{Q^2}\right) ,
		\label{eq: C2 decomposition threshold remainder}
	\end{align}
where $\mu^2 = \muF^2, \muA^2, \muR^2$. The brackets encompass all distributions and next-to-leading power (NLP) threshold logarithms.
Note that the coefficients $C_{p'p}^{\delta,i}$, $C_{p'p}^{+,n,i}$, and $C_{p'p}^{\log,n,i}$ appearing here do not depend on $\tauhat$.
For $C_{p'p}^{\delta,i}$ this is trivial; for the others, any initial dependence on $\tauhat$ can always be eliminated by setting $\tauhat=1$ and realizing that any difference arising in this way can be absorbed in the remainder function $\mathcal{R}^i_{p'p}$.
We note that the last sum in Eq.~\eqref{eq: C2 decomposition threshold remainder} also includes the case $n=0$, corresponding to the finite, non-logarithmic, term at $\tauhat=1$.
As a result, the remainder function $\mathcal{R}^i_{p'p}(\tauhat,\mu^2)$ by construction
vanishes for $\tauhat \rightarrow 1$.
It is of the form
	\begin{align}
		&\mathcal{R}^i_{p'p}(\tauhat,\mu^2) \,\equiv\, \widetilde{\mathcal{R}}^i_{p'p}(\tauhat) \,+ 
        \nonumber \\
        &\sum_{\substack{a,b,c\geq 0\\1\leq a+b+c\leq 2}} \!\!C_{p'p}^{\mu,a,b,c,i}(\tauhat) \log^a\!\left(\frac{\muF^2}{Q^2}\right) \log^b\!\left(\frac{\muA^2}{Q^2}\right) \log^c\!\left(\frac{\muR^2}{Q^2}\right) .
		\label{eq: remainder function definition}
	\end{align}
The terms in brackets as well as the full scale dependence will be given analytically, while the remainder function $\widetilde{\mathcal{R}}^i_{p'p}(\tauhat)$ contains the parametric integrals we evaluate numerically.
Thus, we provide all distributions and the NLP behavior near threshold as $\tauhat\rightarrow 1$ fully analytically.

\section{Results}\label{sec:Results}
In this section, we give the LO and NLO coefficient functions in $\tauhat$ calculated using Eqs.~\eqref{eq: C0(tau) from C(x,z)}--\eqref{eq: C2(tau) from C(x,z)} and \eqref{eq: CDelta(tau) from CDelta(x,z)} as described in the previous section.
The lengthy
NNLO results are decomposed into threshold distributions, NLP threshold terms, and remainder functions, as indicated by Eq.~\eqref{eq: C2 decomposition threshold remainder}.
While the threshold contributions with all scales set equal are explicitly given below, the complete NNLO coefficient functions can be found in \texttt{Mathematica}-readable ancillary files attached to the \texttt{arXiv} submission of this article.
For the reader's convenience, the ancillary files also contain the LO and NLO results given below.\\

To obtain these results, we first converted the NNLO coefficients for standard SIDIS given in Refs.~\cite{Bonino:2024qbh,Bonino:2024wgg} from \texttt{FORM}-readable format to \texttt{Mathematica}-readable format.
Then, we used \texttt{FeynCalc} \cite{Shtabovenko:2023idz,Shtabovenko:2020gxv,Shtabovenko:2016sxi,Mertig:1990an} to replace the number of colors $\NC$ with the Casimir operators $\CA \equiv \NC$ and $\CF \equiv (\NC^2-1)/(2\NC)$, which helps to keep identical terms grouped together.

\begin{figure}
		\centering
		\includegraphics[width=0.8\columnwidth]{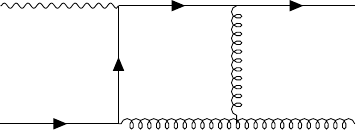}
		\caption{Example one-loop box diagram giving rise to spurious case distinctions at NNLO. 
		As shown in Ref.~\cite{Haug:2025ava}, these case distinctions can be eliminated by introducing the single-valued polylogarithms defined in Eq.~\eqref{eq: SVP definition}.}
		\label{fig: box diagram}
	\end{figure}

While the integration of the NLO coefficients is straightforward, there are some subtleties at NNLO.
For channels already open at NLO, the NNLO coefficients published in Refs.~\cite{Bonino:2024qbh,Bonino:2024wgg} contain case distinctions in the kinematic ($\xhat$,$\zhat$)-plane, which originate from box-type contributions such as the one depicted in Fig.~\ref{fig: box diagram}.
As detailed in Ref.~\cite{Haug:2025ava}\footnote{Indeed, the present work inspired Ref.~\cite{Haug:2025ava}.} these case distinctions can be removed by replacing the appearing polylogarithms $\Li{n}{x}$ with the particular version of single-valued polylogarithms (SVPs) introduced in Ref.~\cite{Haug:2022hkr}\footnote{For $x>1$, the polylogarithms are taken on their principal branch (which is inherited from the principal branch of the logarithm), that is $\mathrm{Li}_n(x>1)\equiv \mathrm{Li}_n(x-\iz)$.} for integers $n\geq 2$ and real $x$,
	\begin{align}
		\svp_n(x) \equiv \sum_{k=0}^{n-1}\frac{\ln^k\!\left|\frac{1}{x}\right|}{k!}\, \mathrm{Li}_{n-k}(x)+\frac{\ln^{n-1}\!\left|\frac{1}{x}\right|}{n!}\ln|1-x|\,.
		\label{eq: SVP definition}
	\end{align}
These SVPs satisfy clean versions of the functional equations of ordinary polylogarithms, without product terms, which is useful for further simplifications.

Additionally, the NNLO coefficients contain superficially divergent denominators of the form $(\xhat-\zhat)^{\kappa}$, $(\xhat+\zhat-1)^{\kappa}$, $(1-2\xhat + \xhat^2-4\xhat\zhat)^{\lambda}$, $(1-\xhat)$, and $(1-\zhat)$, where 
$\kappa=1,2$ and $\lambda= 1/2,1,3/2,2,5/2$ are the denominator powers.
These divergences cancel out in the full coefficients, for example in contributions like $\ln (\xhat/\zhat)/(\xhat -\zhat)$.
To make the cancellation explicit, we combine such terms into regulated functions that are finite in the respective limit.
Definitions of all the regulated functions appearing in our results are given in the ancillary files.

When integrating the non-distribution contributions to the NNLO coefficients as indicated by Eq.~\eqref{eq: one-fold parametric integral from nondist terms}, these regulated functions allow us to decompose the $\xhat$-integral over a sum of terms into a sum of simpler, individually finite integrals.
While we will keep these integrals together to integrate them numerically here, the decomposition into short, regulated integrals is a first step towards a future fully analytic integration.
The analytic $\tauhat$-dependent coefficients thus obtained were cross-checked against direct numerical integrations of the initial $\xhat$,$\zhat$-dependent coefficients.\\

We have also  cross-checked the explicit leading-power (LP) threshold contributions by comparing with independent calculations using threshold resummation as described in Refs.~\cite{Sterman:2006hu,Anderle:2012rq,Abele:2021nyo}.
The threshold distributions in the variable $\tau=xz$ may be readily derived from the known results for threshold resummation in SIDIS differential in $x$ and $z$.
The latter is conventionally performed in double-Mellin moment space, with moment variables $N$ and $M$ conjugate to $x$ and $z$, respectively.
As discussed in Refs.~\cite{Sterman:2006hu,Anderle:2012rq,Abele:2021nyo}, the resummed SIDIS coefficient function is closely related to that for the rapidity-integrated Drell--Yan process, with the replacement $N\to\sqrt{NM}$ in the resummation exponent and appropriate modifications of the hard factor reflecting the space-like rather than time-like nature of the underlying hard scattering.

If we consider our SIDIS observable near threshold, that is, at $\hat{\tau}=\hat{x}\hat{z}\approx 1$, the Mellin moments of the partonic coefficient function with respect to $\hat{\tau}$ are simply obtained by setting $M=N$ in the double-Mellin moments of the conventional SIDIS coefficient function.
This holds true for all our HSFs introduced above -- even the polarized ones -- 
as a result of the spin independence of soft-gluon emission.
Technically, the equality of all coefficient functions arises from $\xhat^i \approx 1$ near threshold in 
Eqs.~\eqref{eq: C0(tau) from C(x,z)}--\eqref{eq: C2(tau) from C(x,z)} and \eqref{eq: CDelta(tau) from CDelta(x,z)}.
Expanding the resulting resummed expression to ${\cal O}(\alpha_s^2)$ and transforming back to $\hat{\tau}$-space, one thus obtains all threshold distributions of the form $[\ln^k(1-\hat{\tau})/(1-\hat{\tau})]_+$, with $k=0,\ldots,3$.
These terms constitute the leading-power threshold approximation to the NNLO SIDIS coefficient function in $\hat{\tau}$-space, and we fully recover all terms -- to be given below -- in our full NNLO calculation.\\

As mentioned above, only the $qq$-channel contributes at LO, and we find that
	\begin{align}
		C_{qq,\mathrm{NS}}^{0,(0)} \,&=\, C_{qq,\mathrm{NS}}^{1,(0)} \,=\, C_{qq,\mathrm{NS}}^{2,(0)} \,=\, C_{qq,\mathrm{NS}}^{\Delta,1,(0)} \,=\, C_{qq,\mathrm{NS}}^{\Delta,2,(0)} 
		\nonumber\\
		&=\, \delta(1-\tauhat) \,.
		\label{eq: C0(tau) results}
	\end{align}
	
Next, we have the NLO contributions to the LO channel, beginning with
	\begin{align}
		C_{qq,\mathrm{NS}}^{0,(1)} \,&=\;  \CF \left[ 8\plusdistOne{\tauhat} \right.
		\nonumber \\
		& - \, 2 \left(\lmuA + \lmuF \right) \plusdistZero{\tauhat}
		\nonumber \\
		& - \left( 8 + \frac{\pi^2}{3} + \frac{3}{2} \lmuA+ \frac{3}{2} \lmuF \right) \delta(1-\tauhat)
		\nonumber \\
		&+ \left(\lmuA+\lmuF\right)(1+\tauhat)
		\nonumber \\
		& \left. -\, 4(1+\tauhat)\ln(1-\tauhat) \,- \left( 4\tauhat + \frac{2}{1-\tauhat}\right) \ln(\tauhat) \right] .
	 \end{align}
Additionally, we have
	\begin{align}
		C_{qq,\mathrm{NS}}^{1,(1)} \,&=\; C_{qq,\mathrm{NS}}^{0,(1)}  \,+\, \CF \left[ -\frac{\tauhat^2+1}{\tauhat} \lmuF \right.
		\nonumber \\
		& + \frac{2(\tauhat^2+1)}{\tauhat}\ln(1-\tauhat) \,+ \left(4\tauhat + 2 - \frac{1}{\tauhat}\right)\ln(\tauhat)
		\nonumber \\
		& \left.-\, \frac{11\tauhat}{2} \,+\, 4 \,+\, \frac{3}{2\tauhat} \right] ,
	\end{align}
and the last unpolarized NLO coefficient associated with the $qq$-channel,
	\begin{align}
		C_{qq,\mathrm{NS}}^{2,(1)} \,&=\; C_{qq,\mathrm{NS}}^{0,(1)}  \,+\, \CF \left[ -\frac{(\tauhat+1)(\tauhat^2+1)}{\tauhat^2}\lmuF \right.
		\nonumber \\
		& +\, \frac{2(\tauhat+1)(\tauhat^2+1)}{\tauhat^2} \ln(1-\tauhat)
		\nonumber \\
		&\left. +\, \frac{4\tauhat^3-\tauhat-1}{\tauhat^2} \ln(\tauhat) \,-\,\frac{(\tauhat-1)^3}{6\tauhat^2} \right] .
	\end{align}
	
The first polarized $qq$-channel coefficient at NLO is
	\begin{align}
		C_{qq,\mathrm{NS}}^{\Delta,1,(1)} \,&=\, \CF \left[ 8\plusdistOne{\tauhat} \right.
		\nonumber \\
		& -\, 2 \left(\lmuA+\lmuF \right) \plusdistZero{\tauhat} 
		\nonumber \\
		& - \left( 8 + \frac{\pi^2}{3} + \frac{3}{2} \lmuA+ \frac{3}{2} \lmuF \right) \delta(1-\tauhat)
		\nonumber \\
		& +\, (1+\tauhat)\lmuA \,+\, \frac{\tauhat-1}{\tauhat}\lmuF
		\nonumber \\
		&  - \left( 2\tauhat + 4 - \frac{2}{\tauhat} \right)\ln(1-\tauhat) \,-\, \frac{1+\tauhat}{\tauhat(1-\tauhat)} \ln(\tauhat)
		\nonumber \\
		&\left. \vphantom{\plusdistOne{\tauhat}} +\, \frac{1-\tauhat^2}{2\tauhat} \right],
	\end{align}
and the second one is
	\begin{align}
		C_{qq,\mathrm{NS}}^{\Delta,2,(1)} \,&=\, C_{qq,\mathrm{NS}}^{\Delta,1,(1)} \,+\, \CF \left[ - \left(1+ \frac{1}{\tauhat^2}\right)\lmuF \right.
		\nonumber \\
		& + \left( 2 + \frac{2}{\tauhat^2}\right)\ln(1-\tauhat) \,-\, \frac{1}{\tauhat^2} \ln(\tauhat)
		\nonumber \\
		& \left. +\, \frac{1}{6}\left( 4\tauhat - 3 - \frac{1}{\tauhat^2}\right) \right] .
	\end{align}
As mentioned, the distributional terms agree for all unpolarized and polarized NLO  $qq$-channel coefficients.

The $gq$-channel starts contributing at NLO, and we find
	\begin{align}
		C_{gq}^{0,(1)} \,&=\, \CF \left[\left(-\tauhat + 2 - \frac{2}{\tauhat} \right) \lmuA \right.
		\nonumber \\
		&+ \left( 2\tauhat - 4 + \frac{4}{\tauhat} \right)\ln(1-\tauhat)
		\nonumber \\
		& \left. + \left( 6\tauhat -2 + \frac{2}{\tauhat} \right) \ln(\tauhat) - \frac{11}{2} \tauhat + 8 - \frac{3}{2\tauhat} \right] .
	\end{align}
The next unpolarized NLO $gq$-channel coefficient is
	\begin{align}
		C_{gq}^{1,(1)} \,&=\, C_{gq}^{0,(1)} \,+\, \CF \left[\left(-6\tauhat - 4 -\frac{1}{\tauhat}\right) \ln(\tauhat)  \right.
		\nonumber \\
		&\left. +\, 11\tauhat - 12 + \frac{1}{\tauhat} \right] ,
	\end{align}
and the last unpolarized NLO coefficient reads
	\begin{align}
		C_{gq}^{2,(1)} \,&=\, C_{gq}^{0,(1)} \,+\, \CF \left[ \left( - 6\tauhat + 2 - \frac{1}{\tauhat} \right) \ln(\tauhat) \right.
		\nonumber \\
		& \left. +\, \frac{17}{3}\tauhat - 7 + \frac{4}{3\tauhat^2} \right] .
	\end{align}
We further have the polarized $gq$-channel coefficients at NLO, which are
	\begin{align}
		C_{gq}^{\Delta,1,(1)} \,&=\, \CF \left[ \left( - \tauhat + 2 - \frac{2}{\tauhat} \right) \lmuA \right. 
		\nonumber \\
		&+ \left( 2\tauhat - 4 + \frac{4}{\tauhat}\right)\ln(1-\tauhat)
		\nonumber \\
		&\left. - \left(2 - \frac{1}{\tauhat}\right)\ln(\tauhat)
		+ \frac{1}{2}\left(\tauhat + 4 - \frac{3}{\tauhat} \right) \right] ,
	\end{align}
and
	\begin{align}
		C_{gq}^{\Delta,2,(1)} \,&=\, C_{gq}^{\Delta,1,(1)} \,+\, \CF \left[ 2\ln(\tauhat) - \frac{2}{3}\tauhat - 1 + \frac{1}{\tauhat} \right.
		\nonumber \\
		& \left. + \frac{2}{3\tauhat^2} \right].
	\end{align}
This channel does not yield  terms with distributions at NLO. The scale logarithms appearing in this channel
are associated with fragmentation and hence have the same coefficient for all five unpolarized and polarized structure functions.

The third channel contributing at NLO is $g \rightarrow q$, and we have
	\begin{align}
		C_{qg}^{0,(1)} \,&= \left( -\tauhat^2 +\tauhat - \frac{1}{2}\right)\lmuF
		\nonumber  \\
		& +\left(2\tauhat^2 -2\tauhat +1\right) \ln(1-\tauhat) \,+\, 2(1-\tauhat) \tauhat \ln(\tauhat) 
		\nonumber\\
		&  +\, \frac{1}{6} \left(\tauhat^2 - 15\tauhat + 12 + \frac{2}{\tauhat} \right) .
	\end{align}
The next unpolarized coefficient contributing to the $qg$-channel is
	\begin{align}
		C_{qg}^{1,(1)} \,&= \left( -\tauhat +1 -\frac{1}{2\tauhat}\right)\lmuF
		\nonumber\\
		&+ \left( 2\tauhat - 2 +\frac{1}{\tauhat} \right)\ln(1-\tauhat)
		\nonumber \\
		& - \left(2\tauhat +4+\frac{1}{\tauhat}\right)\ln(\tauhat) +\frac{7}{2}\tauhat - 2 - \frac{3}{2\tauhat} ,
	\end{align}
and the final NLO one is
	\begin{align}
		C_{qg}^{2,(1)} \,&= \left(-1+\frac{1}{\tauhat} - \frac{1}{2\tauhat^2}\right) \lmuF
		\nonumber \\
		& + \left(2 - \frac{2}{\tauhat} + \frac{1}{\tauhat^2} \right) \ln(1-\tauhat)
		\nonumber \\
		& + \frac{4\tauhat-1}{2\tauhat^2}\ln(\tauhat) - \frac{7\tauhat^2-8\tauhat+1}{2\tauhat^2} .
	\end{align}
Finally, we give the polarized NLO coefficients associated with the $qg$-channel,
	\begin{align}
		C_{qg}^{\Delta,1,(1)} \,&= \left(-1 +\frac{1}{2\tauhat} \right) \lmuF \,+ \left( 2-\frac{1}{\tauhat} \right) \ln(1-\tauhat)
		\nonumber \\
		&+ \frac{1}{\tauhat}\ln(\tauhat) - 3 + \frac{3}{\tauhat} \,,
	\end{align}
and
	\begin{align}
		C_{qg}^{\Delta,2,(1)} \,&=\, \frac{1-2\tauhat}{2\tauhat^2}\lmuF \,+\, \frac{2\tauhat-1}{\tauhat^2}\ln(1-\tauhat)
		\nonumber \\
		& +\, \frac{1-4\tauhat}{2\tauhat^2}\ln(\tauhat) \,+\, \frac{3(1-\tauhat)^2}{2\tauhat^2} \,.
	\end{align}\\

The NNLO coefficient functions are decomposed into distributions, NLP threshold contributions, and remainder functions as indicated by Eq.~\eqref{eq: C2 decomposition threshold remainder}.
Here, we explicitly give the threshold terms that capture the large-$\tauhat$ behavior of the coefficient functions.
In the interest of a compact presentation, all scales are set equal, that is $\muF = \muA = \muR = \mu$.
Results including the full scale dependence and all power-suppressed contributions from the remainder function can be found in the ancillary files.
We denote integer values of the Riemann zeta function as
    \begin{align}
        \zeta_n \equiv \zeta(n) \,,
    \end{align}
while the distributions are abbreviated as
	\begin{align}
		D_{\delta} \equiv \delta(1-\tauhat) \,, \quad D_n \equiv\plusdist{n}{\tauhat} ,
	\end{align}
and the remaining logarithms by
	\begin{align}
		\lt \equiv \log(1-\tauhat) \,, \quad \lmu \equiv \ln\frac{\mu^2}{Q^2}\,.
	\end{align}

Following the notation of Eq.~\eqref{eq: C2 naming convention}, we first list the coefficients that vanish at threshold, suppressing their arguments for brevity,
	\begin{alignat}{3}
		C_{qq,\mathrm{PS}}^{i,(2)} \,&=\, 0 + \mathcal{R}_{qq,\mathrm{PS}}^{i}\,, \qquad
		C_{\qbar q}^{i,(2)} \,&&=\, 0 + \mathcal{R}_{\qbar q}^{i}\,,
		\nonumber \\
		C_{q'q,1}^{i,(2)} \,&=\, 0 + \mathcal{R}_{q'q,1}^{i}\,, \qquad
		C_{q'q,2}^{i,(2)} \,&&=\, 0 + \mathcal{R}_{q'q,2}^{i}\,, 
		\nonumber \\
		C_{q'q,3}^{i,(2)} \,&=\, 0 + \mathcal{R}_{q'q,3}^{i}\,, \qquad
		C_{gg}^{i,(2)} \,&&=\, 0 + \mathcal{R}_{gg}^{i}\,.
	\end{alignat}
	
There are only three NNLO channels with non-vanishing threshold contributions, namely the scattering channels already open at NLO.
First, we have the non-singlet $qq$-channel coefficients, which we decompose as
		\begin{align}
			C_{qq, \mathrm{NS}}^{i,(2)} \,=& \, \CA\CF\, \mathfrak{C}_{qq,\mathrm{NS}}^{A,i} + \Cnew\,\CF\,  \mathfrak{C}_{qq,\mathrm{NS}}^{b,i} + \CF^2\, \mathfrak{C}_{qq,\mathrm{NS}}^{F,i}
			\nonumber \\
			& + \mathcal{R}_{qq,\mathrm{NS}}^{i}\,,
			\\
			C_{qq, \mathrm{NS}}^{\Delta,j,(2)} \,=& \, \CA\CF\, \mathfrak{C}_{qq,\mathrm{NS}}^{A,j} + \Cnew\,\CF\, \mathfrak{C}_{qq,\mathrm{NS}}^{b,j} + \CF^2\, \mathfrak{C}_{qq,\mathrm{NS}}^{F,j}
			\nonumber \\
			& + \mathcal{R}_{qq,\mathrm{NS}}^{\Delta,j}\,,
		\end{align}
where $i=0,1,2$ and $j=1,2$, respectively.
Additionally, we defined
	\begin{align}
		\Cnew \equiv \frac{11\CA-2\NF}{6} \,, 
	\end{align}
with $\NF$ the number of active flavors.
Note that the polarized coefficients only differ from their unpolarized counterparts through the remainders, since as mentioned earlier
the threshold terms are the same for $C^{1,(2)}_{qq,\mathrm{NS}}$ and the polarized $C^{\Delta, 1,(2)}_{qq,\mathrm{NS}}$ as well as for 
$C^{2,(2)}_{qq,\mathrm{NS}}$ and $C^{\Delta, 2,(2)}_{qq,\mathrm{NS}}$.

The threshold contributions to $C_{qq,\mathrm{NS}}^{0,(2)}$ are given by
	\begin{align}
		\mathfrak{C}_{qq,\mathrm{NS}}^{A,0} \,=&\, \left(- 8 \zeta_2 + \frac{16}{3}\right)D_1
		\nonumber \\
		& + \left( \left( 4 \zeta_2 - \frac{8}{3} \right)\lmu + 14 \zeta_3 - \frac{32}{9} \right) D_0
		\nonumber \\
		& \,+ \left[ \left( 6\zeta_3 -\frac{1}{2}\right)\lmu + 18 \zeta_3 + \frac{27\zeta_2^2}{5} - \frac{14\zeta_2}{3} \right.
		\nonumber \\
		&\left. - \frac{23}{8} \right] D_{\delta} + \left( 8\zeta_2 -\frac{16}{3} \right) \lt - \left( 4\zeta_2 - \frac{8}{3} \right) \lmu
		\nonumber \\
		& - 14 \zeta_3 - 4 \zeta_2 + \frac{38}{9} \,,
	\end{align}
in addition to
	\begin{align}
		\mathfrak{C}_{qq,\mathrm{NS}}^{b,0} \,=&\, - 8 D_2 + \left( 8\lmu +\frac{40}{3} \right) D_1
		\nonumber \\
		&  - \left( 2 \lmu^2 + \frac{20\lmu}{3} - 8 \zeta_2 + \frac{56}{9} \right) D_0 - \left[  \frac{3\lmu^2}{2} \right.
		\nonumber \\
		&\left. \vphantom{ \frac{3\lmu^2}{2} } + \left( 6\zeta_2 + \frac{17}{2} \right)\lmu + 6\zeta_3 + \frac{29\zeta_2}{3} + \frac{127}{8} \right] D_{\delta}
		\nonumber \\
		& + 8 \lt^2 - \left( 8\lmu + \frac{76}{3} \right) \lt + 2 \lmu^2 + \frac{38\lmu}{3}
		\nonumber \\
		&  - 8\zeta_2 + \frac{134}{9} \,,
	\end{align}
as well as
	\begin{align}
		\mathfrak{C}_{qq,\mathrm{NS}}^{F,0} \,=&\, 32 D_3  - 48 \lmu D_2
		\nonumber \\
		&+ \left(16\lmu^2 - 24\lmu - 80 \zeta_2 - 64\right) D_1
		\nonumber \\
		& + \left( 12\lmu^2 + \left( 40\zeta_2 +32\right) \lmu + 64 \zeta_3 \right) D_0 
		\nonumber \\
		&  - \left[ \left( 8\zeta_2 - \frac{9}{2} \right) \lmu^2 + \left( 44\zeta_3 - 12\zeta_2 - \frac{93}{4} \right) \lmu \right.
		\nonumber \\
		& \left. + 15 \zeta_3 + \frac{28\zeta_2^2}{5} - \frac{61\zeta_2}{2} - \frac{511}{16} \right] D_{\delta}  - 32\lt^3
		\nonumber \\
		& +\left( 48\lmu + 40\right)\lt^2 
		\nonumber \\
		& - \left( 16\lmu^2 + 16\lmu - 80\zeta_2 - 64\right) \lt - 4\lmu^2 
		\nonumber \\
		&- \left(40\zeta_2 + 38\right)\lmu - 64\zeta_3 - 42\zeta_2 -16 \,.
	\end{align}
	
	\begin{figure*}
		\centering
		\includegraphics[width=\textwidth]{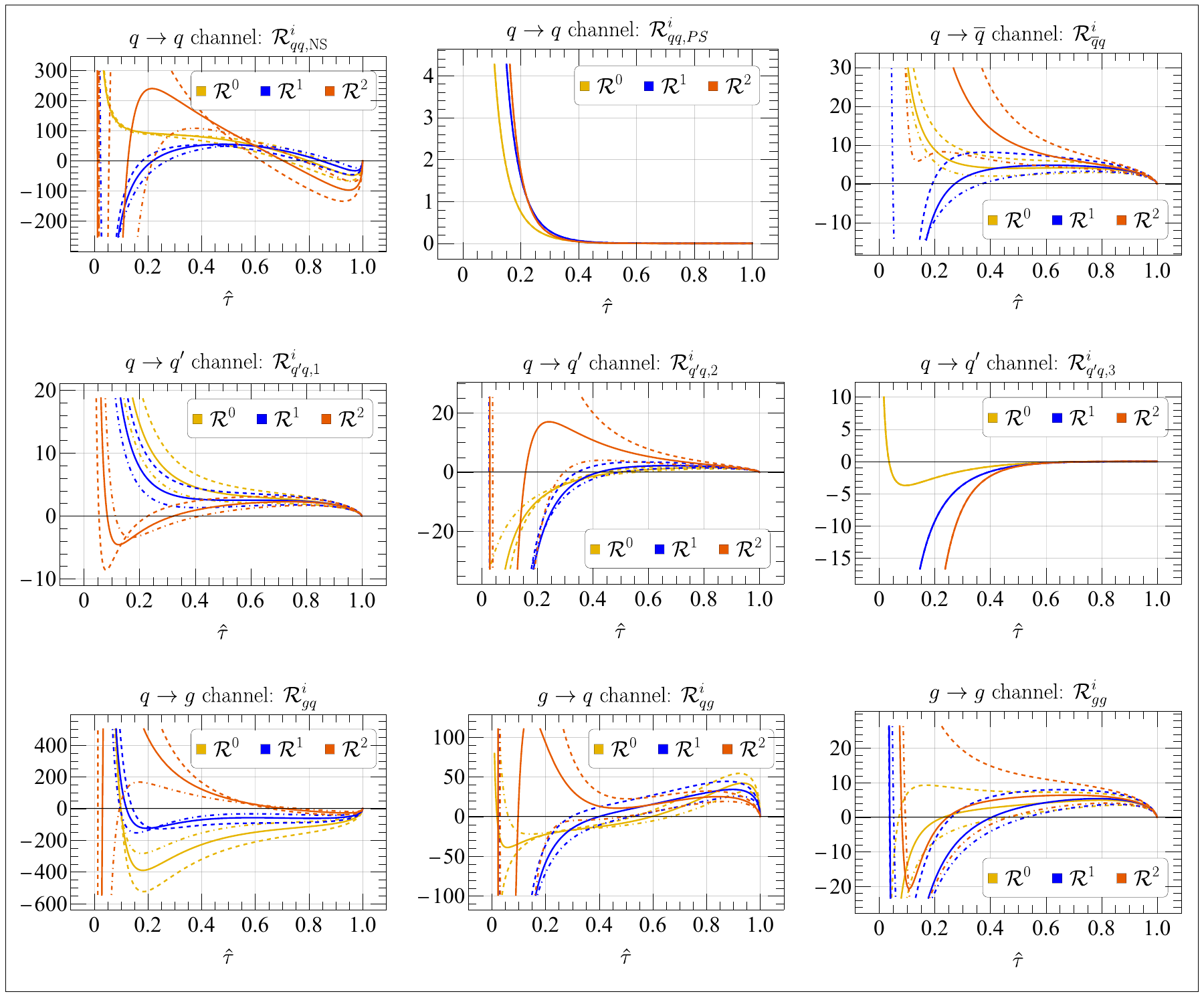}
		\caption{The unpolarized remainder functions $\mathcal{R}^i_{p'p}$ for each coefficient defined in Eq.~\eqref{eq: C2 naming convention}.
		All scales are set equal, $\muF = \muA = \muR = \mu$.
		To showcase the scale dependence, the dashed lines are evaluated at $\mu^2 = 2 Q^2$, the solid lines at $\mu^2 = Q^2$, and the dash-dotted lines at $\mu^2= Q^2/2$.
		Note that $\mathcal{R}^{i}_{qq,\mathrm{PS}}$ and $\mathcal{R}^{i}_{q'q,3}$ are independent of $\mu^2$.}
		\label{fig: Remainder linear plots}
	\end{figure*}
    
Furthermore, we have the threshold contributions to $C_{qq,\mathrm{NS}}^{1,(2)}$ and its polarized counterpart $C_{qq,\mathrm{NS}}^{\Delta,1,(2)}$, which are given by
	\begin{align}
		\mathfrak{C}_{qq,\mathrm{NS}}^{A,1} \,=\,& \mathfrak{C}_{qq,\mathrm{NS}}^{A,0} - \left( 4\zeta_2 - \frac{8}{3} \right) \lt + \left(2\zeta_2 - \frac{4}{3} \right) \lmu
		\nonumber \\
		& + 7 \zeta_3 - \frac{16}{9} \,,
		\\
		\mathfrak{C}_{qq,\mathrm{NS}}^{b,1} \,=\,& \mathfrak{C}_{qq,\mathrm{NS}}^{b,0} - 4\lt^2 + \left(4\lmu +\frac{20}{3} \right) \lt - \lmu^2 
		\nonumber \\
		&- \frac{10\lmu}{3} + 4\zeta_2 - \frac{28}{9} \,,
		\\
		\mathfrak{C}_{qq,\mathrm{NS}}^{F,1} \,=\,& \mathfrak{C}_{qq,\mathrm{NS}}^{F,0} + 16\lt^3 - 24\lmu \lt^2 + \left( 8 \lmu^2 - 12\lmu - 40\zeta_2 \right.
		\nonumber \\
		& \left. \vphantom{\lmu^2} - 32 \right) \lt + 6\lmu^2 + \left(20\zeta_2 +16\right)\lmu + 32\zeta_3 \,.
	\end{align}
The threshold contributions to $C_{qq,\mathrm{NS}}^{2,(2)}$ and its polarized counterpart $C_{qq,\mathrm{NS}}^{\Delta,2,(2)}$ are given by 
	\begin{align}
		\mathfrak{C}_{qq,\mathrm{NS}}^{A,2} \,=\,& \mathfrak{C}_{qq,\mathrm{NS}}^{A,0} - \left( 8 \zeta_2 - \frac{16}{3} \right) \lt + \left( 4\zeta_2 - \frac{8}{3} \right) \lmu
		\nonumber\\
		& + 14\zeta_3 - \frac{32}{9} \,,
		\\
		\mathfrak{C}_{qq,\mathrm{NS}}^{b,2} \,=\,& \mathfrak{C}_{qq,\mathrm{NS}}^{b,0} - 8\lt^2 + \left( 8\lmu +\frac{40}{3} \right) \lt - 2\lmu^2
		\nonumber\\
		& -\frac{20\lmu}{3} + 8 \zeta_2 - \frac{56}{9} \,,
		\\
		\mathfrak{C}_{qq,\mathrm{NS}}^{F,2} \,=\,& \mathfrak{C}_{qq,\mathrm{NS}}^{F,0} + 32\lt^3 - 48\lmu \lt^2  + \left( 16\lmu^2 - 24\lmu \right.
		\nonumber \\
		& \left. \vphantom{\lmu^2} - 80\zeta_2 - 64 \right) \lt + 12\lmu^2 + \left(40\zeta_2 +32\right)\lmu
		\nonumber\\
		&+ 64\zeta_3 \,.
	\end{align}
	
As at NLO, the distribution terms are also identical for all $qq$-channel non-singlet NNLO coefficients. This is again a result of the threshold approximation in which $\xhat^i \approx 1$ near threshold in Eqs.~\eqref{eq: C0(tau) from C(x,z)}--\eqref{eq: C2(tau) from C(x,z)} 
and \eqref{eq: CDelta(tau) from CDelta(x,z)}. 

Next, we have the contributions to the $q \rightarrow g$ channel,
	\begin{align}
		C_{gq}^{i,(2)} \,&=\, \CA\CF\, \mathfrak{C}_{gq}^{A} \,+\, \CF^2 \, \mathfrak{C}_{gq}^{F} \,+\, \mathcal{R}_{gq}^{i} \,,
		\\
		C_{gq}^{\Delta,j,(2)} \,&=\, \CA\CF\, \mathfrak{C}_{gq}^{A} \,+\, \CF^2 \, \mathfrak{C}_{gq}^{F} \,+\, \mathcal{R}_{gq}^{\Delta,j} \,,
	\end{align}
where $i=0,1,2$ and $j=1,2$, respectively.
Note that these coefficients differ only by their remainder terms; the threshold terms which agree for all five unpolarized and polarized coefficients are given by
	\begin{align}
		\mathfrak{C}_{gq}^{A} \,=&\,  \frac{13}{6} \lt^3 - \left( 3\lmu + \frac{1}{2} \right) \lt^2 + \left( \lmu^2 + 3 \zeta_2 + \frac{3}{2} \right) \lt 
		\nonumber \\
		& - \left(3\zeta_2+1\right) \lmu  + \frac{\zeta_3}{2} + \frac{7\zeta_2}{2} - \frac{1}{2} \,,
		\\
		\mathfrak{C}_{gq}^{F} \,=&\, \frac{35}{6} \lt^3 - \left(9\lmu - \frac{3}{2} \right) \lt^2 
		\nonumber \\
		& + \left( 3\lmu^2 - 7\lmu - 25\zeta_2 - \frac{21}{2} \right) \lt  + \frac{9 \lmu^2}{4}
		\nonumber\\
		& + \left( 14 \zeta_2 + \frac{5}{2} \right) \lmu + 19\zeta_3 - 3 \zeta_2 - \frac{37}{4}\,.
	\end{align}
	
	\begin{figure*}
		\centering
		\includegraphics[width=\textwidth]{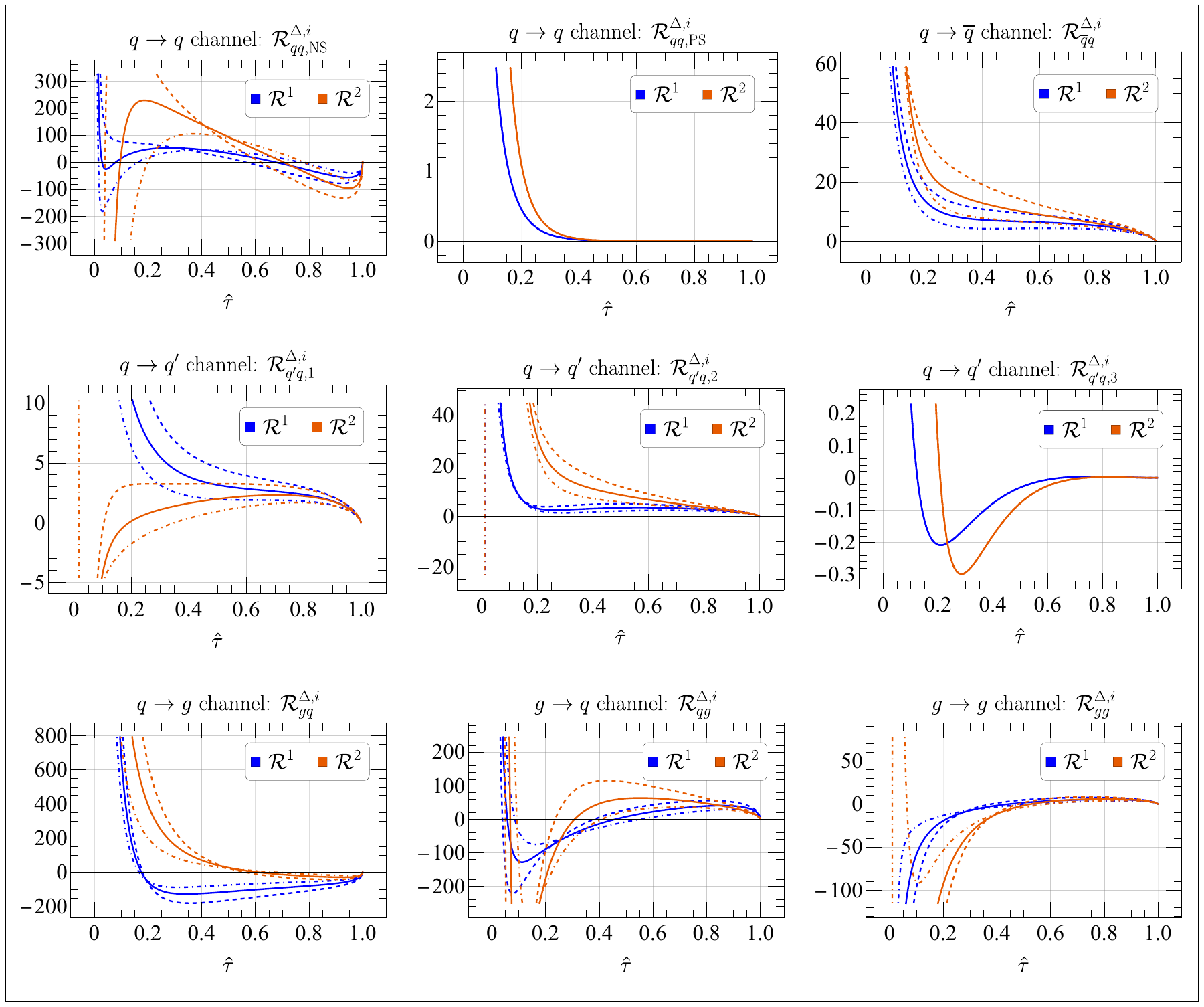}
		\caption{The polarized remainder functions $\mathcal{R}^{\Delta,i}_{p'p}$ for each coefficient defined in Eq.~\eqref{eq: C2 naming convention}.
		All scales are set equal, $\muF = \muA = \muR = \mu$.
		To showcase the scale dependence, the dashed lines are evaluated at $\mu^2 = 2 Q^2$, the solid lines at $\mu^2 = Q^2$, and the dash-dotted lines at $\mu^2= Q^2/2$.
		Note that $\mathcal{R}^{\Delta,i}_{qq,\mathrm{PS}}$ and $\mathcal{R}^{\Delta,i}_{q'q,3}$ are independent of $\mu^2$.}
		\label{fig: Remainder linear plots polarized}
	\end{figure*}
	
Finally, we have the NNLO contributions for the $g \rightarrow q$ channel,
	\begin{align}
		C_{qg}^{i,(2)} \,&=\, \CA\, \mathfrak{C}_{qg}^A \,+\, \CF \mathfrak{C}_{qg}^F \,+\, \mathcal{R}_{qg}^{i} \,,
		\\
		C_{qg}^{\Delta,j,(2)} \,&=\, \CA\, \mathfrak{C}_{qg}^A \,+\, \CF \mathfrak{C}_{qg}^F \,+\, \mathcal{R}_{qg}^{\Delta,j} \,,
	\end{align}
where $i=0,1,2$ and $j=1,2$.
Once again, these coefficients differ only by their remainder terms, the threshold terms which agree for all five unpolarized and polarized coefficients are given by
	\begin{align}
		\mathfrak{C}_{qg}^A \,=&\, \frac{13}{12}\lt^3 - \frac{3}{2} \lmu \lt^2 + \left( \frac{\lmu^2}{2} - 3\zeta_2 + \frac{3}{4} \right) \lt
		\nonumber \\
		& + \left(\frac{3\zeta_2}{2} - \frac{1}{2}\right) \lmu + \frac{\zeta_3}{4} - \frac{1}{2} \,,
	\end{align}
and
	\begin{align}
		\mathfrak{C}_{qg}^F \,=&\, \frac{35}{12} \lt^3  - \left(\frac{9\lmu}{2} + \frac{3}{2}\right) \lt^2
		\nonumber \\
		&+ \left( \frac{3\lmu^2}{2} - \frac{3\lmu}{2} - 8\zeta_2 -\frac{21}{4} \right) \lt + \frac{9\lmu^2}{8}
		\nonumber \\
		& + \left(4\zeta_2 +\frac{11}{4}\right)\lmu + \frac{19\zeta_3}{2} + \frac{3\zeta_2}{2} - \frac{5}{4}.
	\end{align}\\
	
The unpolarized remainder functions $\mathcal{R}^i_{p'p}$ we did not give as explicit analytic expressions are plotted for $0.01\leq \tauhat \leq 1$ in Fig.~\ref{fig: Remainder linear plots}.
Similarly, the corresponding polarized remainder functions $\mathcal{R}^{\Delta,i}_{p'p}$ are shown over the same range of $\tauhat$ in Fig.~\ref{fig: Remainder linear plots polarized}.
Recall that by construction, all remainder functions vanish at threshold ($\tauhat \rightarrow 1$).
As mentioned above, the remainder functions still contain one-fold parametric integrals, which originate from both regular non-distributional terms and single plus distributions in $\xhat$ or $\zhat$ (see Table \ref{tab:distribution replacement rules} in the \hyperref[app:Dealing with distributions]{Appendix} for the replacement rules for distributions).
To create these plots, the parametric integrals were interpolated numerically.

First, we combined the individual parametric integrals into a single parametric integral for each color factor.
This not only reduces the corresponding numerical uncertainty but also decreases the computation time for the numerical integration at fixed values of $\tauhat$.
Next, we used \texttt{Mathematica}'s \texttt{FunctionInterpolation} feature to construct interpolating functions consisting of piecewise cubic polynomials, setting the options such that the numerical uncertainty is smaller than $10^{-8} + |r|\, 10^{-6}$ on a result of size $r$.\footnote{For $\tauhat>0.99$, this numerical uncertainty is $10^{-4} + |r|10^{-4}$ for the (unpolarized and polarized) non-singlet $qq$-channel interpolations, and $10^{-5} + |r|10^{-6}$ for the $qg$-channel interpolations. The numerical uncertainty of the unpolarized non-singlet $qq$ interpolations is $10^{-8} + |r| 10^{-5}$ for $\tauhat < 0.99$.}\\

Recall that the complete coefficient functions including the full scale dependence of all distributions, NLP threshold logarithms, and the remainder functions can be found in the ancillary files attached to the \texttt{arXiv} submission of this article.
There are three ancillary files in \texttt{Mathematica}-readable format, one file containing the unpolarized partonic coefficients, another file containing the polarized coefficients, and a third file for inserting and numerically evaluating the regulating functions appearing in the one-fold parametric integrals in the remainder functions.
In these files, the remainder functions are given both in numerically interpolated form and as one-dimensional parametric integrals, allowing for convenient numerical evaluation while also providing a starting point for future analytic investigations.

\section{Phenomenological studies}\label{sec:Phenomenological studies}

\begin{figure*}
        \centering
        \includegraphics[width=\textwidth]{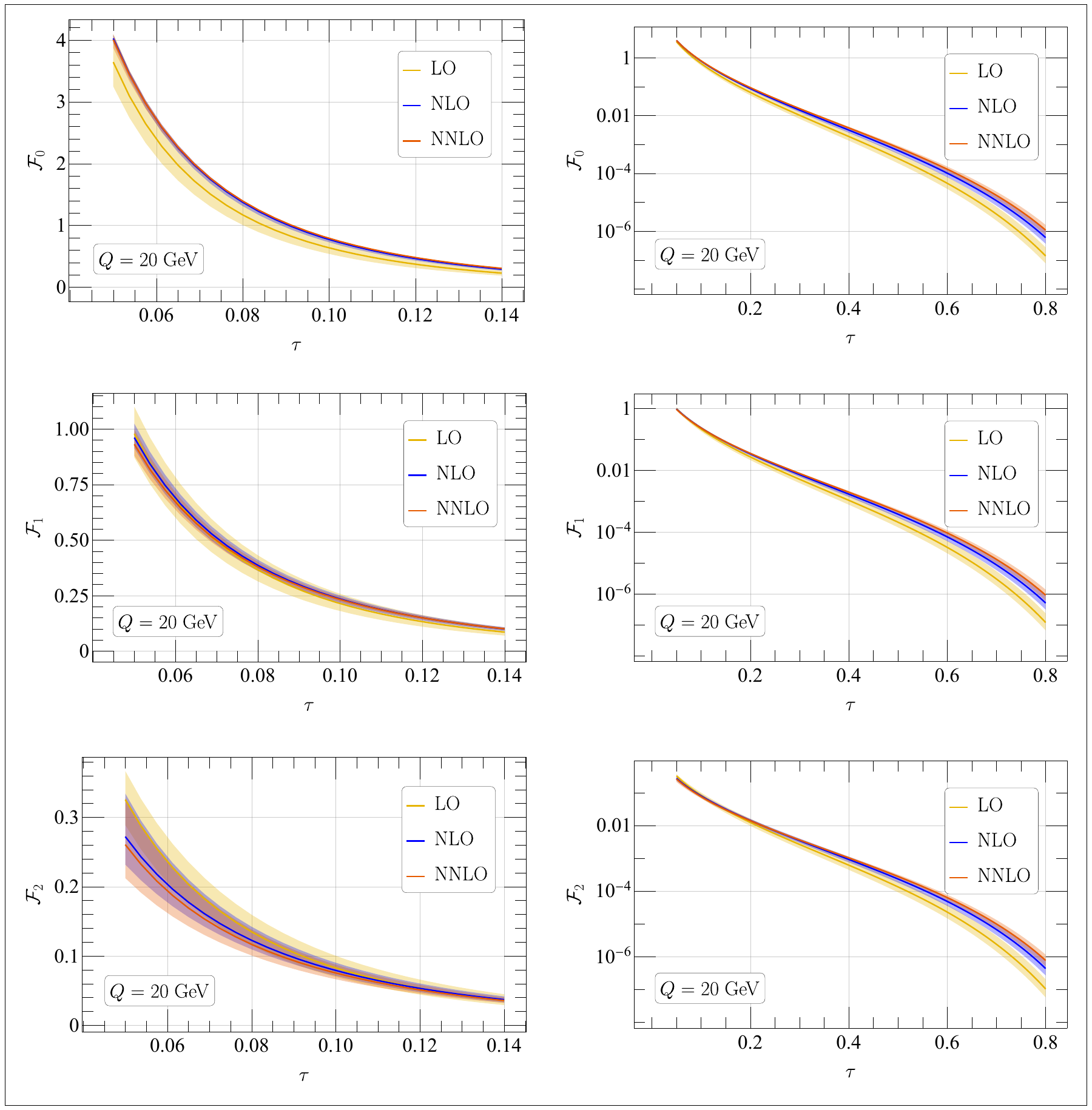}
        \caption{The unpolarized HSFs $\mathcal{F}_i(\tau,Q^2,\mu^2)$ at LO, NLO, and NNLO as functions of $\tau$, where $\mu$ collectively denotes $\muF,\muA,\muR$.
        For the central values all scales are set equal with $\muF = \muA = \muR = Q = \unit[20]{GeV}$.
        The bands result from a seven-point scale variation of $\muF=\muA$ and $\muR$ by a factor of two around the central value.
        The left plots show the small-$\tau$ behavior on a linear scale, while the right plots display a wider range of $\tau$ on a logarithmic scale.
        }
	   \label{fig: Plot7ptVariationFullGrid}
    \end{figure*}

    \begin{figure*}
		\centering
		\includegraphics[width = \textwidth]{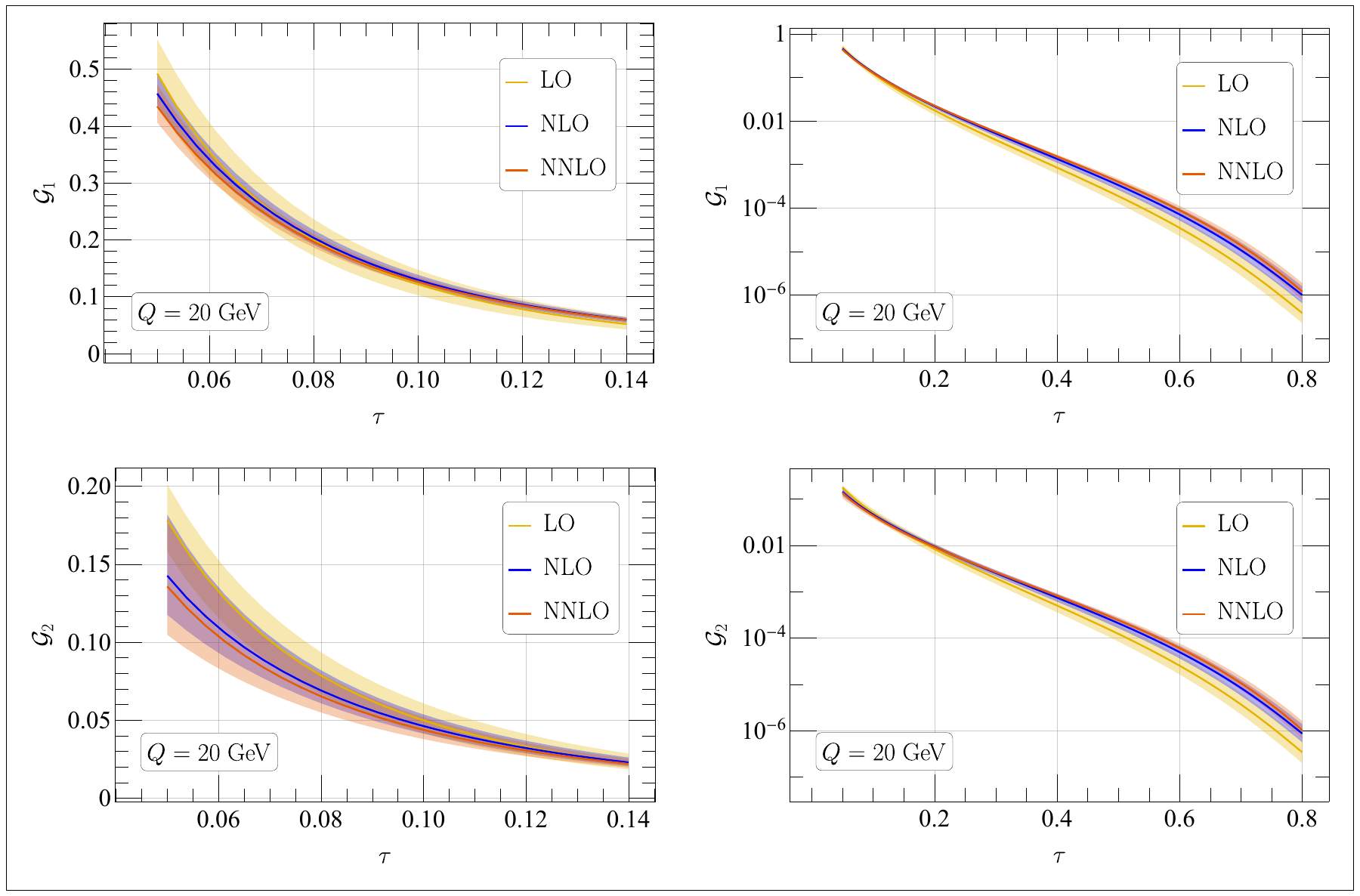}
		\caption{The polarized HSFs $\mathcal{G}_i(\tau,Q^2,\mu^2)$ at LO, NLO, and NNLO as functions of $\tau$, where $\mu$ collectively denotes $\muF,\muA,\muR$.
        For the central values, all scales are set equal with $\muF = \muA = \muR = Q = \unit[20]{GeV}$.
        The bands result from a seven-point scale variation of $\muF=\muA$ and $\muR$ by a factor of two around the central value.
        The left plots show the small-$\tau$ behavior on a linear scale, while the right plots display a wider range of $\tau$ on a logarithmic scale.
        }
		\label{fig: Plot7ptVariationFullGridPol}
	\end{figure*}

In the following, we provide phenomenological predictions for the $\tau$-dependent hadronizing structure functions and cross sections in
$ep$ scattering at the upcoming EIC.
According to the factorization formulas in Eqs.~\eqref{eq: factorization F(tau)} and \eqref{eq: factorization g(tau)}, the HSFs are computed by convoluting the partonic coefficient functions with the convolution of PDF and FF for the specific partonic sub-process.

We use the unpolarized PDF set \texttt{NNPDF40} \cite{NNPDF:2021njg}, the polarized PDF set \texttt{BDSSV24} \cite{Borsa:2024mss}, and the FF set \texttt{BDSSV22} \cite{Borsa:2022vvp} for $\pi^+$ production throughout. The \texttt{BDSSV} helicity PDFs and FFs are provided only at NLO and NNLO, so we use the respective NLO sets for our LO plots.
For the strong coupling $\as$, we use the interpolation provided by NNPDF40 with $\as(M_Z) = 0.118$.
To plot the structure functions, we imported the PDFs and FFs provided in \texttt{LHAPDF} format \cite{Buckley:2014ana} into \texttt{Mathematica} using the \texttt{ManeParse} package \cite{Clark:2016jgm}, before convoluting them with our results for the partonic coefficients, which are given in \texttt{Mathematica}-readable format.

For our phenomenological studies, we first choose the representative hard scale of $Q=\unit[20]{GeV}$, which is within the reach of the upcoming EIC.
The EIC will have a center-of-momentum energy in the range
$\unit[20]{GeV} \leq \sqrt{s} \leq \unit[100]{GeV}$ (upgradable to $\unit[140]{GeV}$) \cite{AbdulKhalek:2021gbh}, from which $Q$ follows via $Q^2 = x y s\leq s$.
Thus, our choice of $Q=\unit[20]{GeV}$ is sufficiently large for reliable perturbative treatment while remaining easily experimentally accessible at the EIC.
As mentioned in Sec.~\ref{sec:SIDIS cross section and structure functions in tau} (see Eq.~\eqref{eq:taurange}), we impose the cut $\tau\geq Q^2/s$, which for $Q=\unit[20]{GeV}$ and EIC energies means $\tau \gtrsim 0.020$.
However, the BDSSV22 FFs we use only reach down to momentum fractions $\geq 0.05$, which therefore sets the lower $\tau$-boundary of our plots at $Q=\unit[20]{GeV}$.
To further explore the $Q$-dependence of the structure functions and the resulting cross sections, we later use a range of values between $\unit[5]{GeV} \leq Q \leq \unit[80]{GeV}$, again imposing the appropriate cut on $\tau$.
Additionally, we study the differential cross sections at different values of $Q$ for $\sqrt{s}=\unit[140]{GeV}$, corresponding to a future upgraded EIC configuration.
For our phenomenological studies, we set the initial- and final-state factorization scales equal throughout, $\muF=\muA$.\\

\begin{figure}
	\centering
	\includegraphics[width=0.5\textwidth]{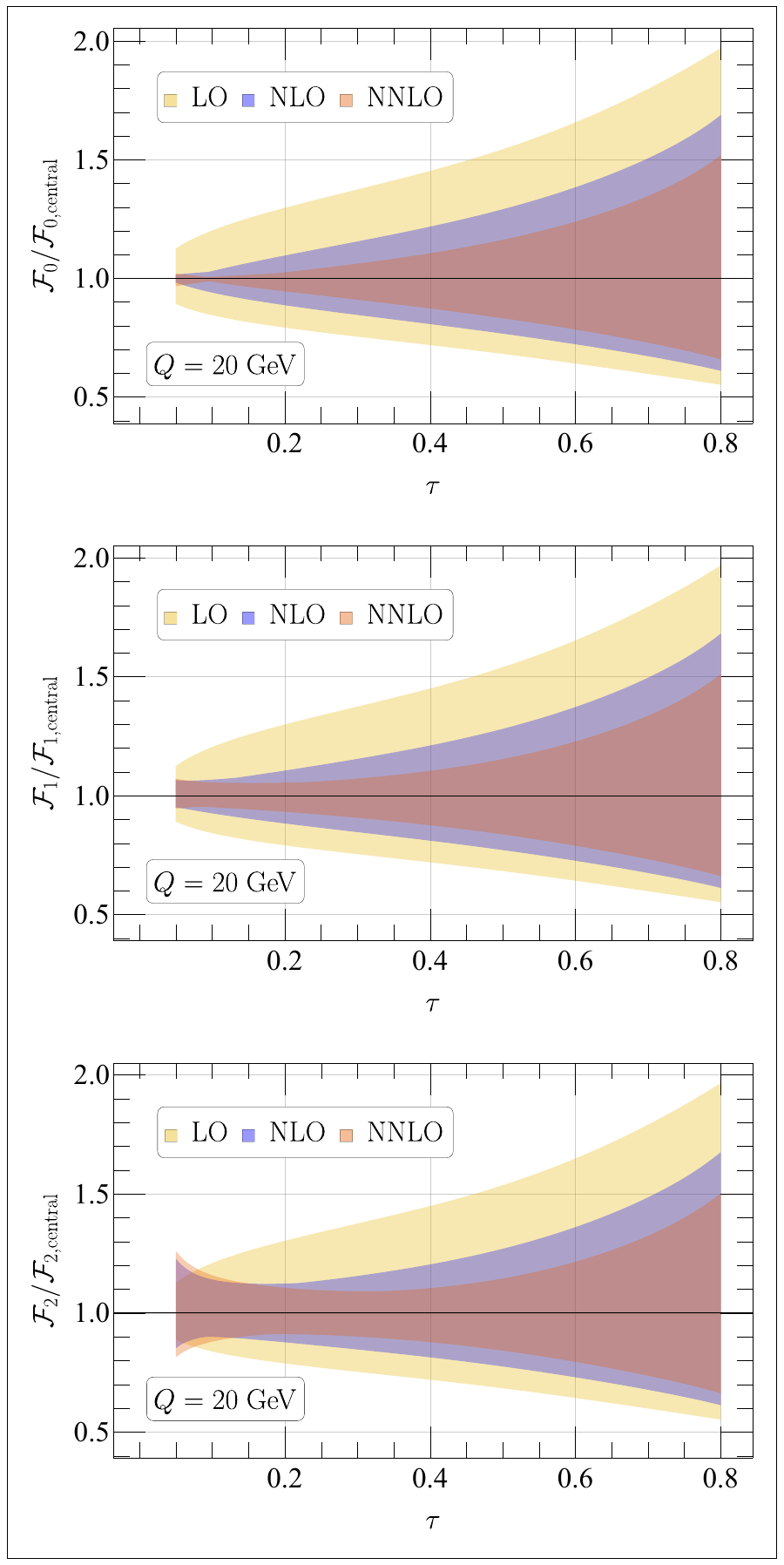}
	\caption{The relative seven-point scale-variation bands $\mathcal{F}_i(\mu^2,Q^2) / \mathcal{F}_i(\mu^2=Q^2,Q^2)$ for the unpolarized HSFs at LO, NLO, and NNLO as functions of $\tau$, where $\mu$ collectively denotes $\muF, \muA, \muR$.
	The scales $\muF=\muA$ and $\muR$ are varied by factors of two around the central choice $\muF = \muA = \muR = Q = \unit[20]{GeV}$, while the denominator is kept fixed to the central prediction at each perturbative order.}
	\label{fig: PlotRelative7ptVariationFullGrid}
\end{figure}

\begin{figure}
	\centering
	\includegraphics[width=0.5\textwidth]{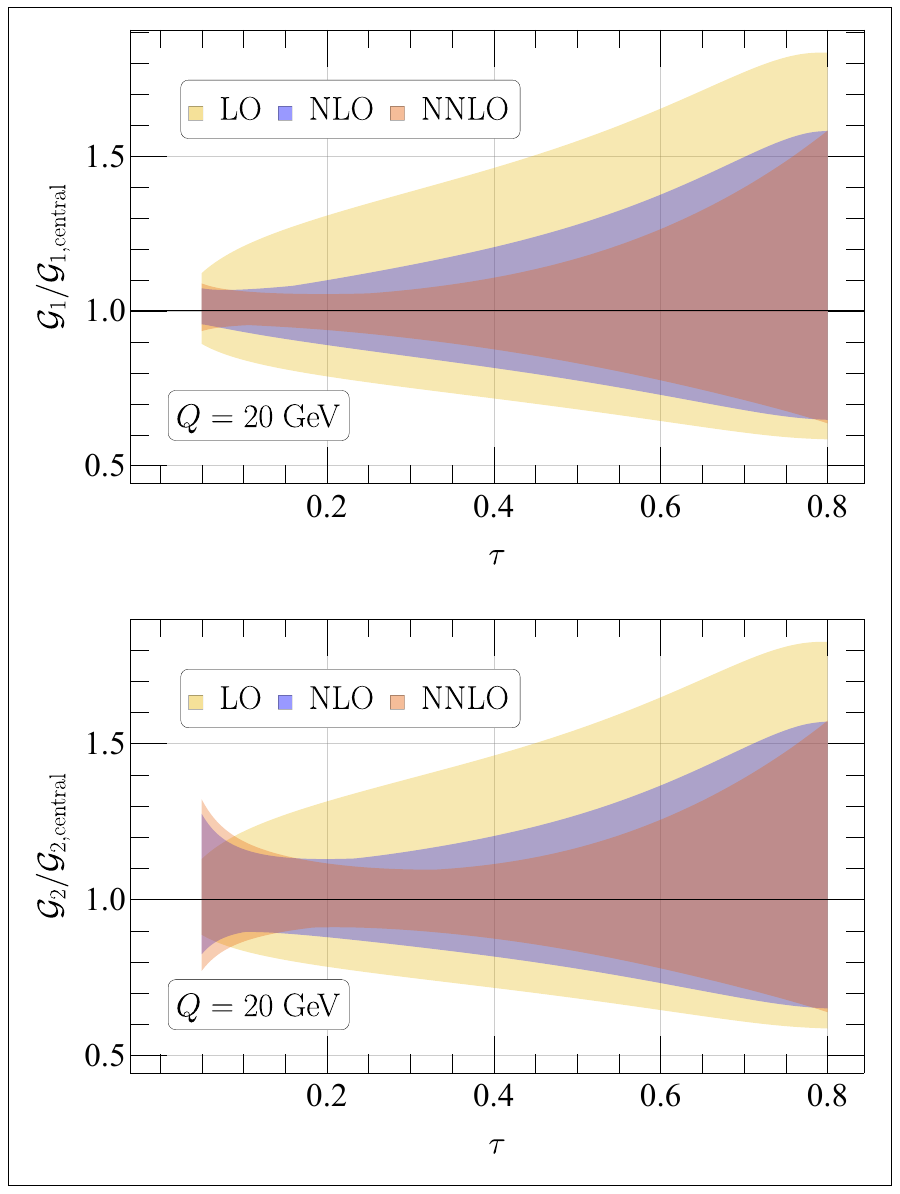}
	\caption{The relative seven-point scale-variation bands $\mathcal{G}_i(\mu^2,Q^2) / \mathcal{G}_i(\mu^2=Q^2,Q^2)$ for the polarized HSFs at LO, NLO, and NNLO as functions of $\tau$, where $\mu$ collectively denotes $\muF, \muA, \muR$.
	The scales $\muF=\muA$ and $\muR$ are varied by factors of two around the central choice $\muF = \muA = \muR = Q = \unit[20]{GeV}$, while the denominator is kept fixed to the central prediction at each perturbative order.}
	\label{fig: PlotRelative7ptVariationFullGridPol}
\end{figure}

Figure~\ref{fig: Plot7ptVariationFullGrid} shows the three unpolarized HSFs
$\mathcal{F}_{0,1,2}$ at LO, NLO, and NNLO as functions of $\tau$, while Fig.~\ref{fig: Plot7ptVariationFullGridPol} shows the corresponding polarized structure functions $\mathcal{G}_{1,2}$.
The central scales are fixed at $\muF = \muA = \muR= Q=\unit[20]{GeV}$.
The bands correspond to the seven-point scale variation of $(\muF=\muA,\muR)$ around the central scale value, 
where the scales are individually varied by factors of two up and down, with the extreme variations $(\muF=\muA= 2Q,\muR=Q/2)$, $(\muF=\muA= Q/2,\muR=2Q)$ discarded.
This serves as a proxy for missing higher-order contributions. 
The left sides of  Figs.~\ref{fig: Plot7ptVariationFullGrid} and \ref{fig: Plot7ptVariationFullGridPol} show the small-$\tau$ behavior of the structure functions on a linear scale, while the right-hand-side plots use a logarithmic $y$-axis for a larger range of $0.05 \leq \tau \leq 0.8$.
We observe that the perturbative corrections are positive for a wide range of $\tau$, with the NLO prediction larger than the LO one, and the NNLO prediction larger than the NLO one.
For small $\tau$, the NNLO predictions become smaller than the NLO ones, which in turn are smaller than the LO predictions.
Overall, the scale dependence decreases with increasing perturbative order. 
    
In order to better compare the scale dependence at  NNLO with that at NLO and LO, plots of the relative seven-point scale-variation bands $\mathcal{F}_i(\mu^2, Q^2) / \mathcal{F}_i(\mu^2=Q^2,Q^2)$ in the unpolarized case are given in Fig.~\ref{fig: PlotRelative7ptVariationFullGrid}, where $\mu=\muF,\muA,\muR$ collectively refers to all scales.
Similarly, Fig.~\ref{fig: PlotRelative7ptVariationFullGridPol} plots the relative seven-point scale-variation bands $\mathcal{G}_i(\mu^2,Q^2) / \mathcal{G}_i(\mu^2=Q^2,Q^2)$ in the polarized case.
As generally expected, the scale sensitivity decreases with increasing perturbative order, indicating improved perturbative stability.
We further observe that the scale-variation bands widen towards larger $\tau$, where the structure functions are small.
For small $\tau$, the relative size of the NLO and NNLO bands for $\mathcal{F}_2$ and $\mathcal{G}_2$ increases significantly.
This can be partly attributed to the factor of $\xi^{-i}$ in the factorization formulas \eqref{eq: factorization F(tau)} and \eqref{eq: factorization g(tau)}, which emphasizes the region of smaller $\tau$ where scale evolution of the PDFs and FFs is more rapid.

\begin{figure}
    \centering
    \includegraphics[width=0.5\textwidth]{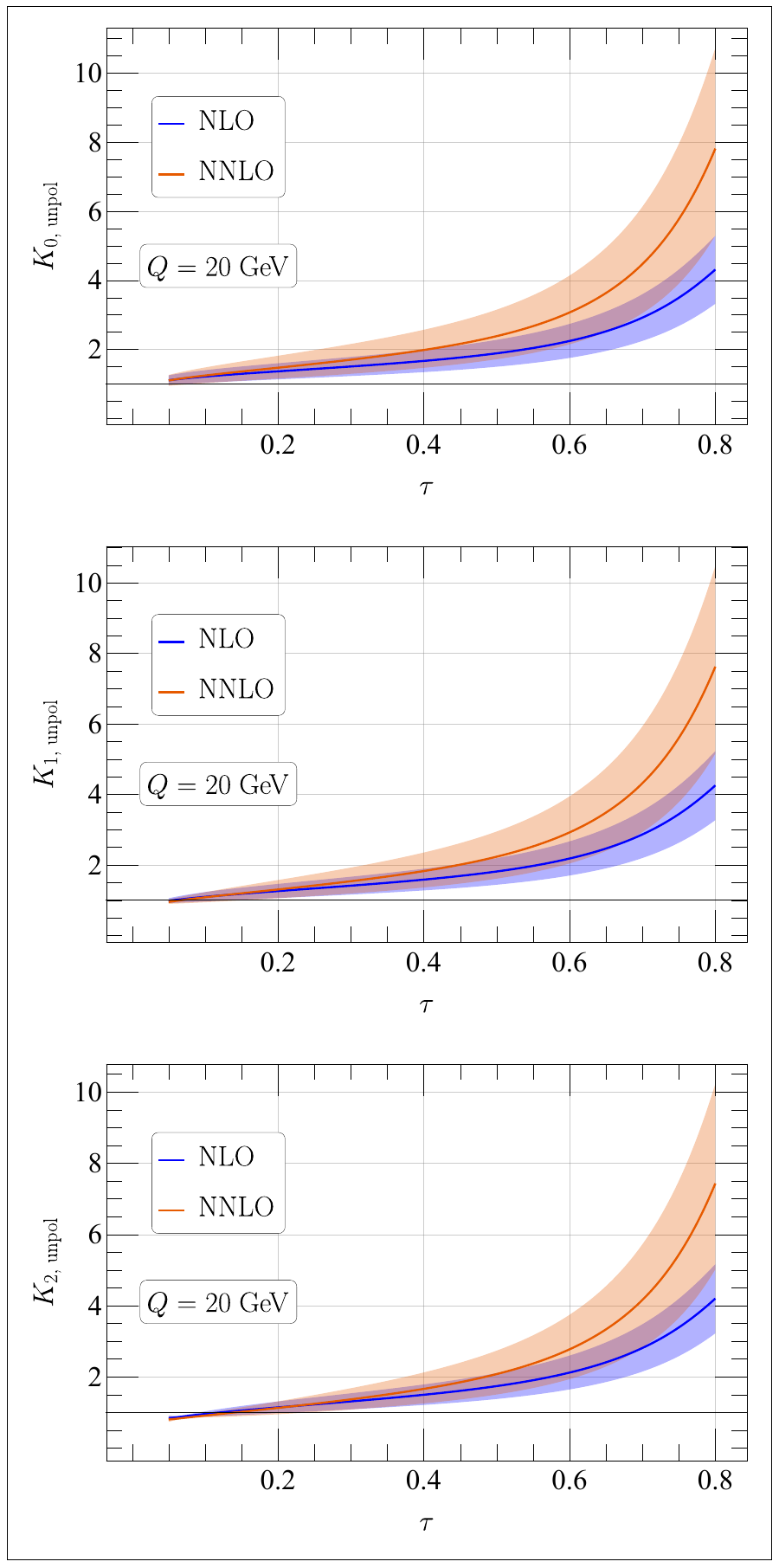}
    \caption{The unpolarized $K$-factors $K_{i,\mathrm{unpol}} = \mathcal{F}_i^{\mathrm{N(N)LO} } / \mathcal{F}_i^{\mathrm{LO}}$ as functions of $\tau$.
        For the central values, all scales are set equal with $\muF = \muA = \muR = Q = \unit[20]{GeV}$.
        The bands result from a seven-point scale variation of $\muF=\muA$ and $\muR$ by a factor of two around the central value.}
    \label{fig:PlotKFactorsWith7ptVariationFullGrid}
\end{figure}

\begin{figure}
    \centering
    \includegraphics[width=0.5\textwidth]{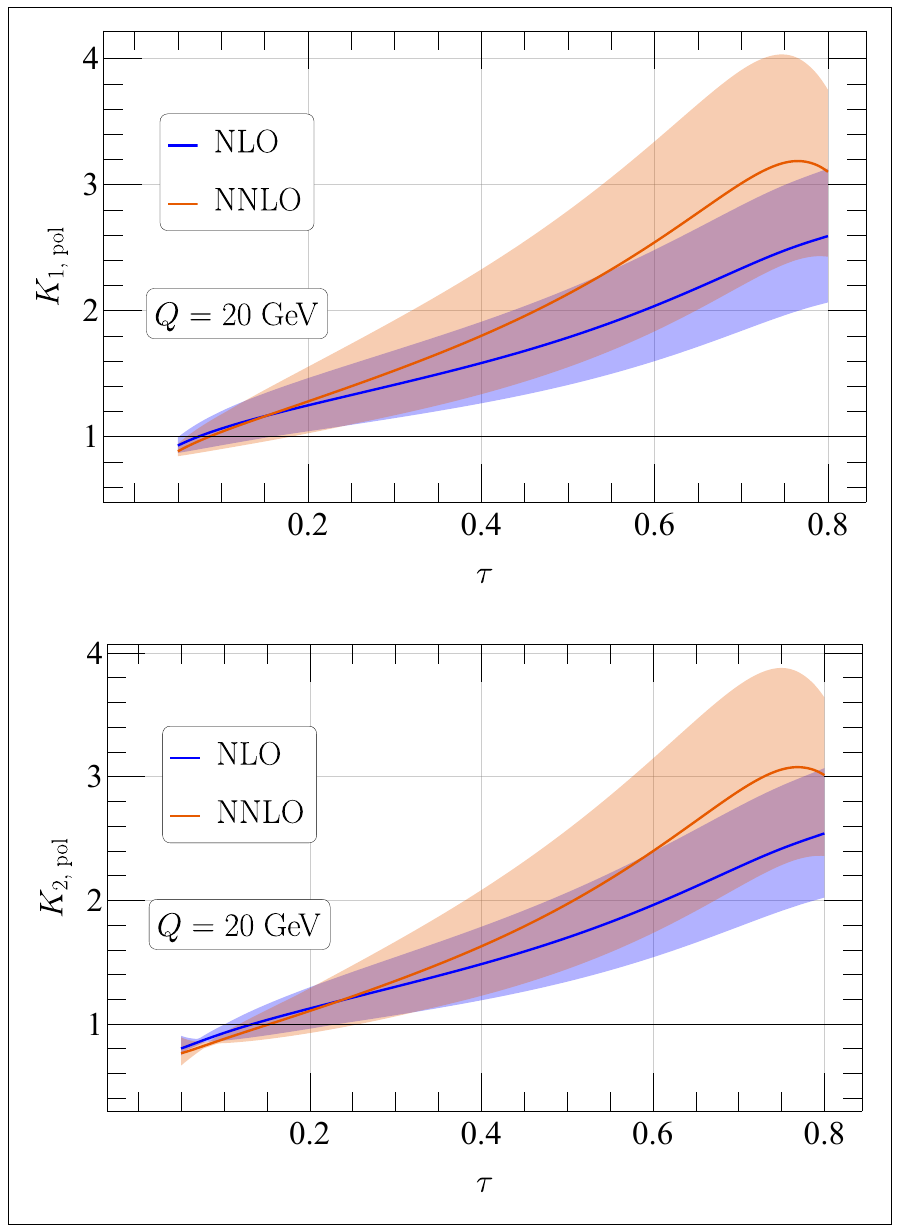}
    \caption{The polarized $K$-factors $K_{i,\mathrm{pol}} = \mathcal{G}_i^{\mathrm{N(N)LO} } / \mathcal{G}_i^{\mathrm{LO}}$ as functions of $\tau$.
        For the central values, all scales are set equal with $\muF = \muA = \muR = Q = \unit[20]{GeV}$.
        The bands result from a seven-point scale variation of $\muF=\muA$ and $\muR$ by a factor of two around the central value.}
    \label{fig:PlotKFactorsWith7ptVariationFullGridPol}
\end{figure}

To quantify the importance of higher-order perturbative corrections, we examine the $K$-factors defined by the ratio $K^{(n)} = \text{N}^n\text{LO}/\text{LO}$ for $n=1,2$.
Figure~\ref{fig:PlotKFactorsWith7ptVariationFullGrid} shows the unpolarized $K$-factors
    \begin{align}
        K_{i,\mathrm{unpol}}^{(n)}\left(\mu^2,Q^2\right)  \,=\, \frac{\mathcal{F}_i^{(n)}\left(\mu^2,Q^2\right)}{\mathcal{F}_i^{(0)}\left(\mu^2,Q^2\right)} \,.
    \end{align}
Similarly, Figure~\ref{fig:PlotKFactorsWith7ptVariationFullGridPol} shows the polarized $K$-factors
    \begin{align}
        K_{i,\mathrm{pol}}^{(n)}\left(\mu^2,Q^2\right) \,=\, \frac{\mathcal{G}_i^{(n)}\left(\mu^2,Q^2\right)}{\mathcal{G}_i^{(0)}\left(\mu^2,Q^2\right)} \,.
    \end{align}
As before, for the central values we set all scales equal to $\muF = \muA = \muR= Q=\unit[20]{GeV}$. The bands again result from a seven-point scale variation of $\muF=\muA$ and 
$\muR$ by a factor of two around the central value.
The $K$-factors become particularly large towards the upper end of the considered $\tau$-range.
This is expected as a result of the threshold logarithms in $(1-\hat\tau)$ becoming particularly large. 

\begin{figure*}
    \centering
    \includegraphics[width=\textwidth]{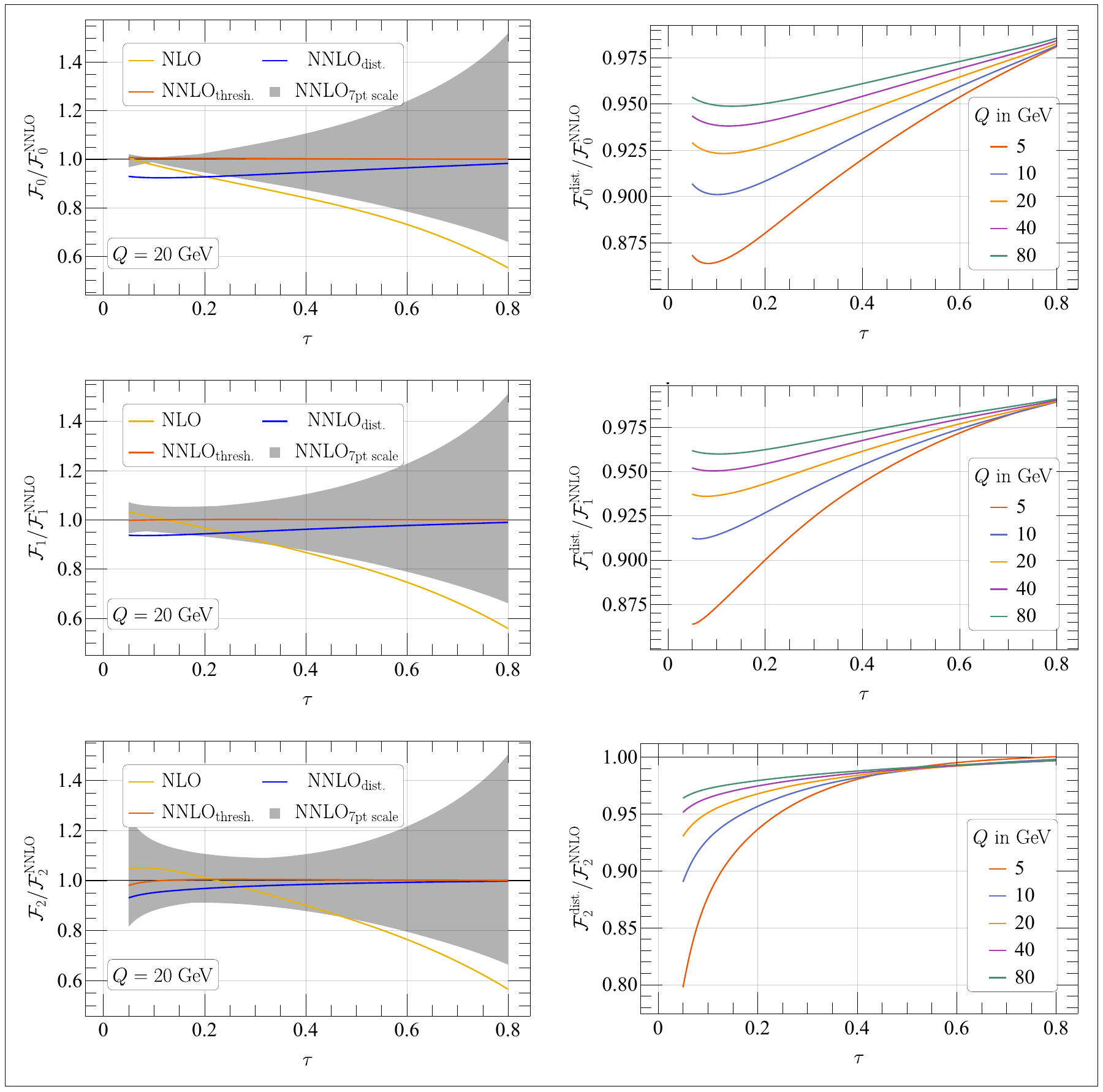}
    \caption{The ratios $\mathcal{F}_i/ \mathcal{F}_i^{\mathrm{NNLO}}$ for $i=0,1,2$ (top to bottom) as functions of $\tau$.
    The left panels show the ratios for $Q=\unit[20]{GeV}$, with the numerator evaluated at NLO, NNLO including only distributions, and NNLO additionally including next-to-leading power threshold contributions.
    The gray bands in the left plots show the seven-point scale variation of the full NNLO result, varying $\muF=\muA$ and $\muR$ by a factor of two around the central value while keeping the denominator fixed at its central NNLO value.
    The right panels show the ratio $\mathcal{F}_i^{\mathrm{dist.}}/ \mathcal{F}_i^{\mathrm{NNLO}}$ for $Q=\unit[5,10,20,40,80]{GeV}$.
     For the central predictions, all scales are set equal with $\muF=\muA=\muR=Q$.}
    \label{fig:PlotThresholdContributionsVsFullNNLOFullGrid}
\end{figure*}

\begin{figure*}
    \centering
    \includegraphics[width=\textwidth]{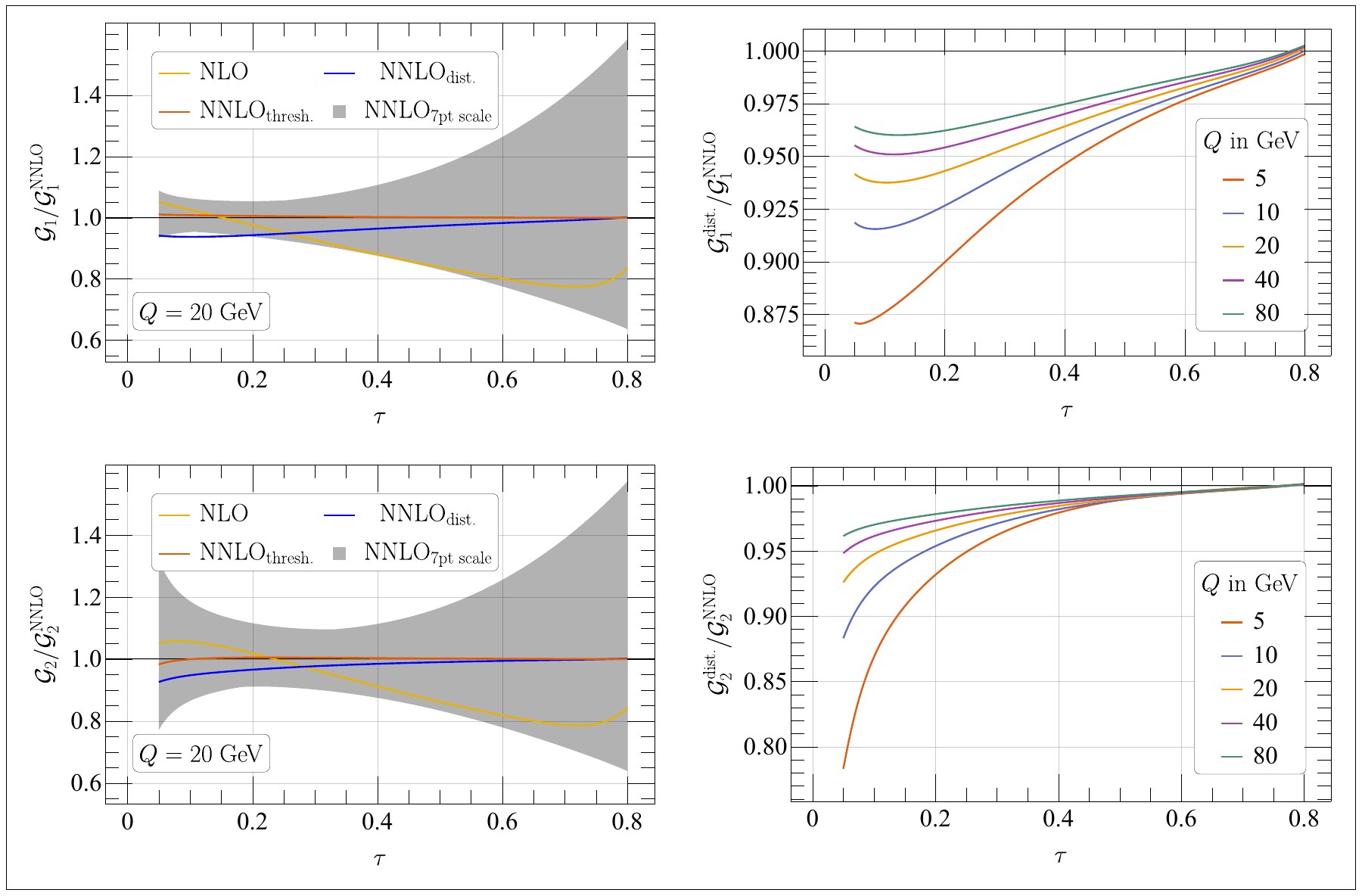}
    \caption{The ratios $\mathcal{G}_i/ \mathcal{G}_i^{\mathrm{NNLO}}$ for $i=1,2$ (top to bottom) as functions of $\tau$.
    The left panels show the ratios for $Q=\unit[20]{GeV}$, with the numerator evaluated at NLO, NNLO including only distributions, and NNLO additionally including next-to-leading power threshold contributions.
    The gray bands in the left plots show the seven-point scale variation of the full NNLO result, varying $\muF=\muA$ and $\muR$ by a factor of two around the central value while keeping the denominator fixed at its central NNLO value.
    The right panels show the ratio $\mathcal{G}_i^{\mathrm{dist.}}/ \mathcal{G}_i^{\mathrm{NNLO}}$ for $Q=\unit[5,10,20,40,80]{GeV}$.
    For the central predictions, all scales are set equal with $\muF=\muA=\muR=Q$.}
    \label{fig:PlotThresholdContributionsVsFullNNLOFullGridPol}
\end{figure*}

To examine the perturbative convergence further, it is instructive to look at successive orders in the perturbative series.
Figures~\ref{fig:PlotThresholdContributionsVsFullNNLOFullGrid} and \ref{fig:PlotThresholdContributionsVsFullNNLOFullGridPol} show the ratios $\mathcal{F}_i^{\mathrm{NLO}}/ \mathcal{F}_i^{\mathrm{NNLO}}$ and $\mathcal{G}_i^{\mathrm{NLO}}/ \mathcal{G}_i^{\mathrm{NNLO}}$, which take values between $1.1$ and $0.6$ for the considered range of $\tau$.
In addition to the baseline NLO/NNLO ratios, the left panels of these figures also show the ratios $\mathcal{F}_i/\mathcal{F}_i^{\mathrm{NNLO}}$ and $\mathcal{G}_i/\mathcal{G}_i^{\mathrm{NNLO}}$ with the numerators evaluated at NNLO including only distributions, and evaluated at NNLO including both distributions and NLP threshold contributions. 
Also included in the left panels is the relative size of the seven-point scale-variation bands at NNLO.
We observe that for $Q=\unit[20]{GeV}$ the NNLO terms with distributions deviate by less than 10 percent from the full NNLO result 
for the whole range of $\tau$ shown, converging towards the complete NNLO result for large $\tau$. 
Including both distributions and NLP threshold contributions gives an excellent approximation to the full NNLO down to almost the very end of the plotted range at $\tau = 0.05$.
These are exactly the parts of the NNLO partonic coefficients we give in fully analytic form, see Eq.~\eqref{eq: C2 decomposition threshold remainder}.
The right panels of Figs.~\ref{fig:PlotThresholdContributionsVsFullNNLOFullGrid} and \ref{fig:PlotThresholdContributionsVsFullNNLOFullGridPol} show the relative contributions 
by terms with distributions in $\tauhat$ to the full NNLO result, for $Q=\unit[5,10,20,40,80]{GeV}$.
Due to the cut $\tau \geq Q^2/s$, these curves are valid for sufficiently large $s$.
We observe that distributional contributions yield an increasingly close approximation to the full NNLO result for even smaller $\tau$ with increasing values of $Q$.

\begin{figure}
    \centering
    \includegraphics[width=0.5\textwidth]{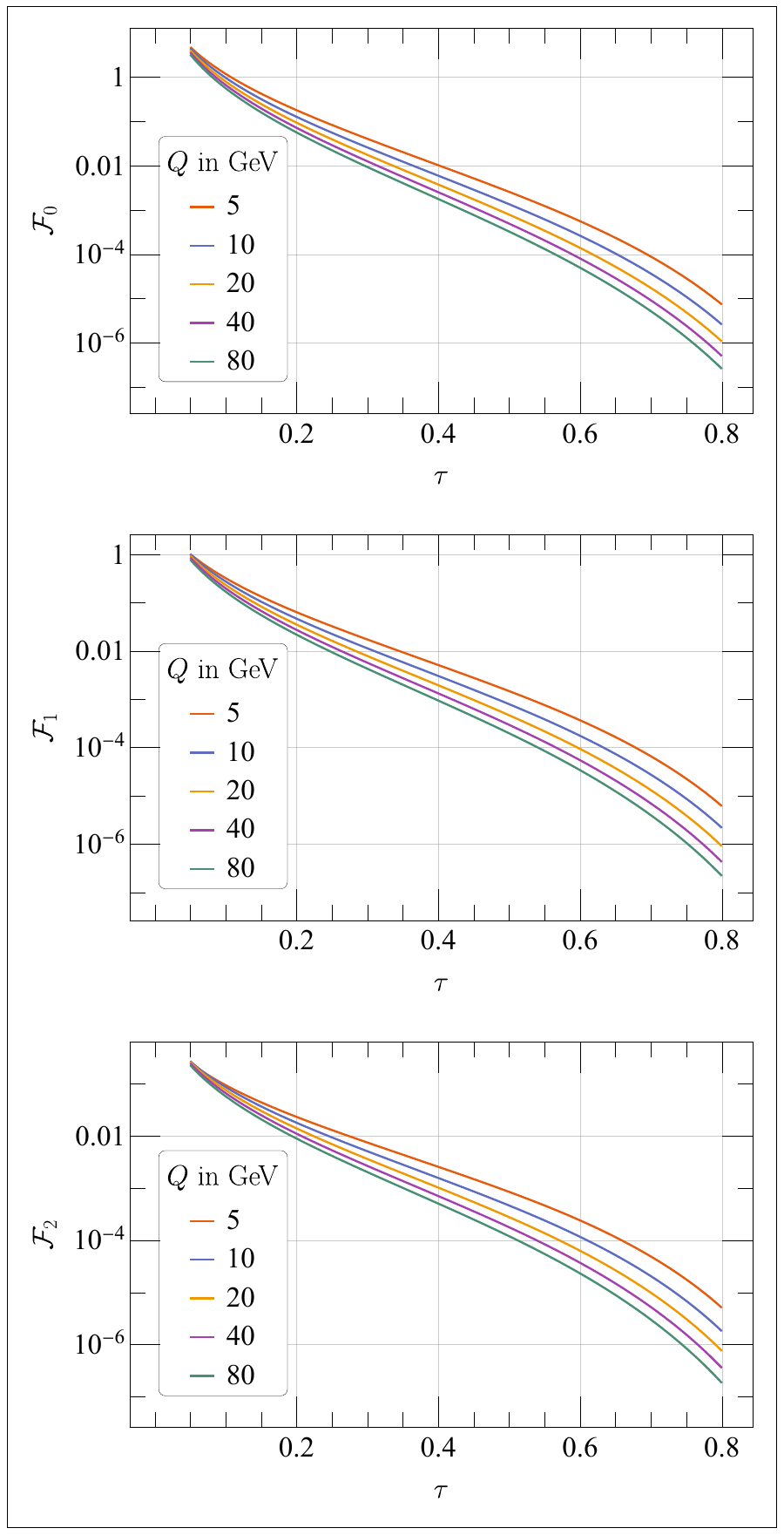}
    \caption{The unpolarized HSFs $\mathcal{F}_i$ at NNLO as functions of $\tau$ at representative values of $Q$.
    All scales are set equal with $\muF=\muA=\muR=Q$.}
    \label{fig:PlotNNLOAtDifferentScalesFullGrid}
\end{figure}

\begin{figure}
        \centering
        \includegraphics[width=0.5\textwidth]{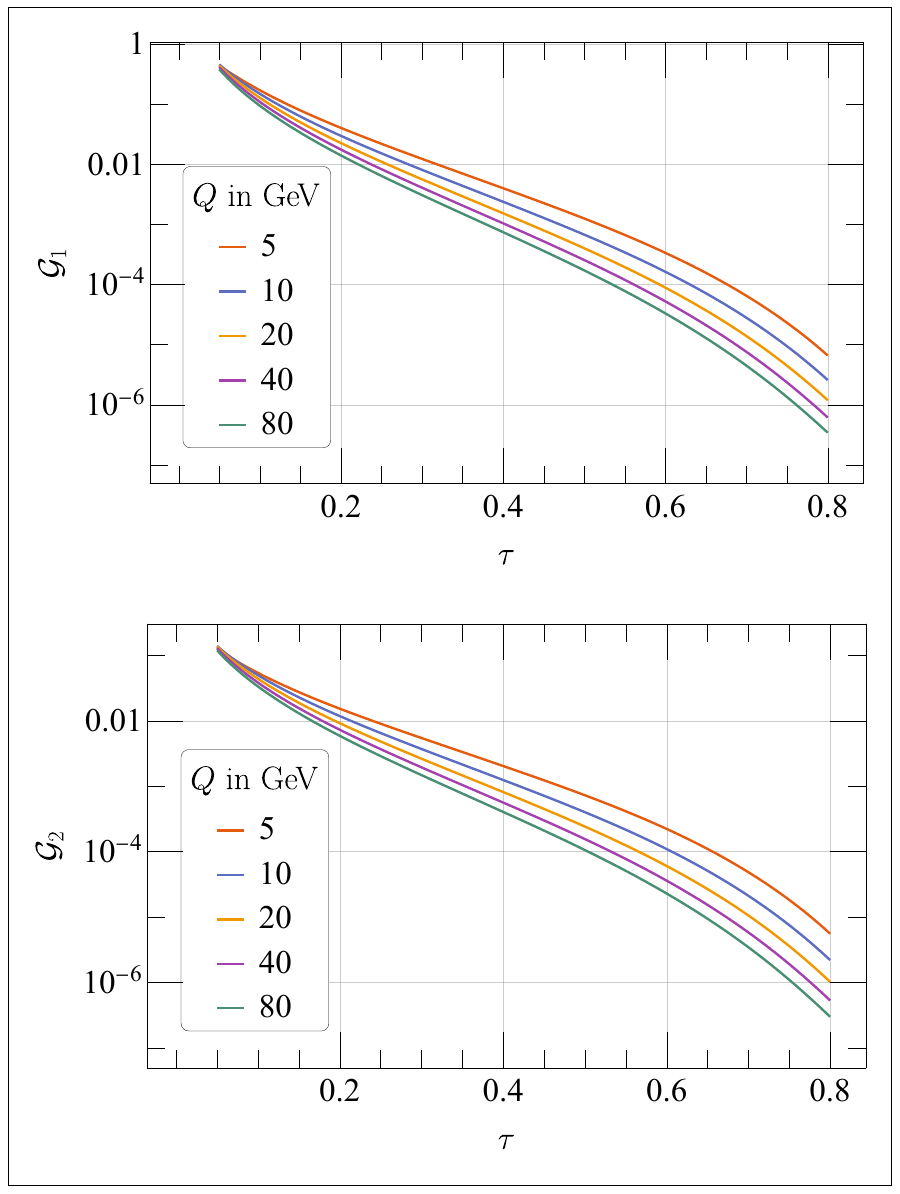}
        \caption{The polarized HSFs $\mathcal{G}_i$ at NNLO as functions of $\tau$ at representative values of $Q$.
        All scales are set equal with $\muF=\muA=\muR=Q$.}
        \label{fig:PlotNNLOAtDifferentScalesFullGridPol}
    \end{figure}

Next,  in Figs.~\ref{fig:PlotNNLOAtDifferentScalesFullGrid} (unpolarized case) and \ref{fig:PlotNNLOAtDifferentScalesFullGridPol} (polarized case), 
we consider the NNLO HSFs as functions of $\tau$ at increasing values of $Q$.
Since $Q \leq \sqrt{s}$, the chosen values of $Q = \unit[5,10,20,40,80]{GeV}$ are within the kinematic reach 
of the upcoming EIC.
For these plots, we set all scales equal throughout.
The structure functions generally decrease with increasing $Q$, which can be attributed to the evolution of the 
(polarized) PDFs and FFs, and to the running of the strong coupling.

\begin{figure}
        \centering
        \includegraphics[width=0.5\textwidth]{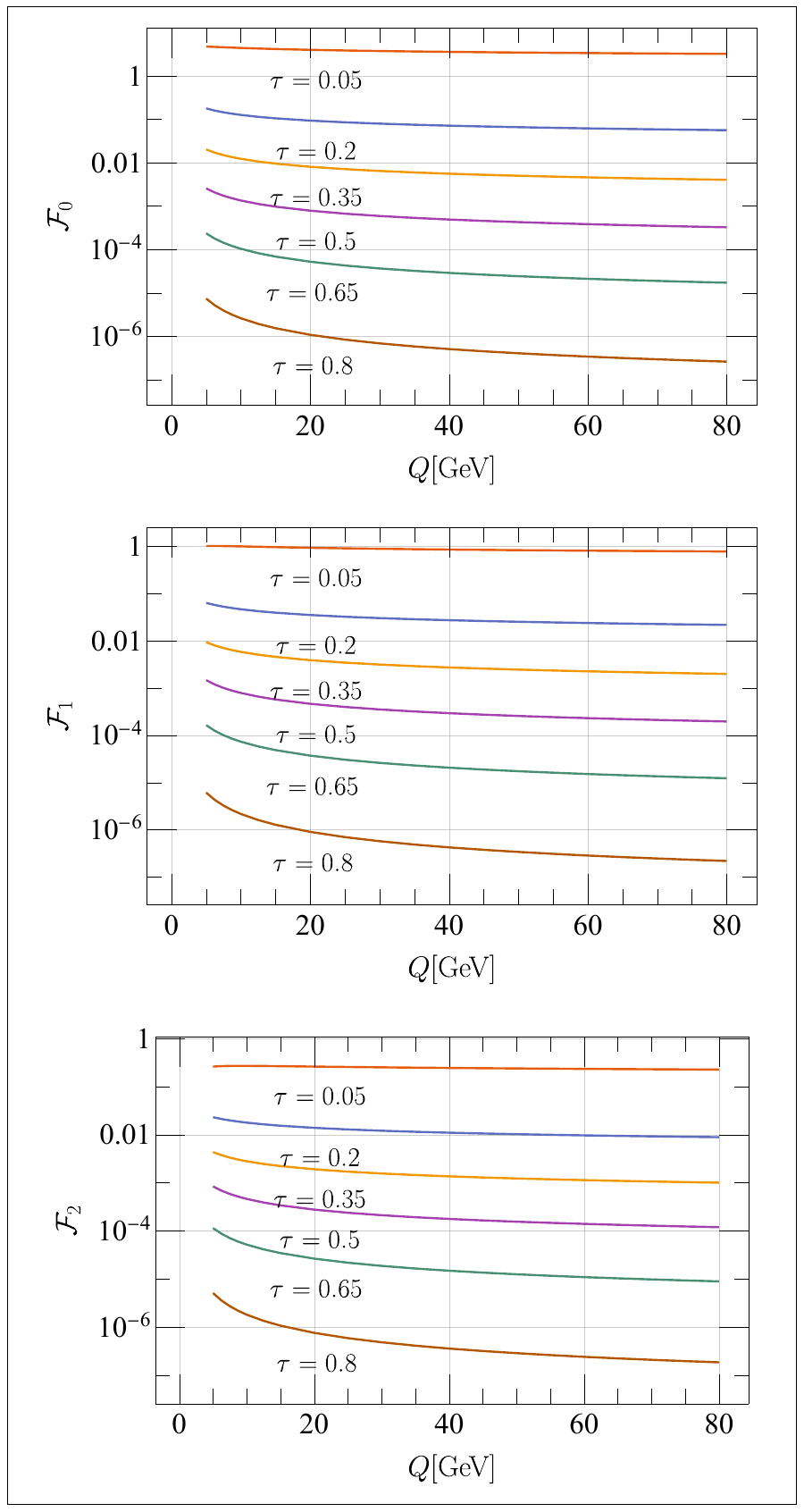}
        \caption{The unpolarized HSFs $\mathcal{F}_i$ at NNLO as functions of $Q$ for representative values of $\tau$, which are given underneath the respective curves.
        All scales are set equal with $\muF=\muA=\muR=Q$.}
        \label{fig:PlotNNLOFunctionOfQFullGrid}
    \end{figure}

\begin{figure}
        \centering
        \includegraphics[width=0.5\textwidth]{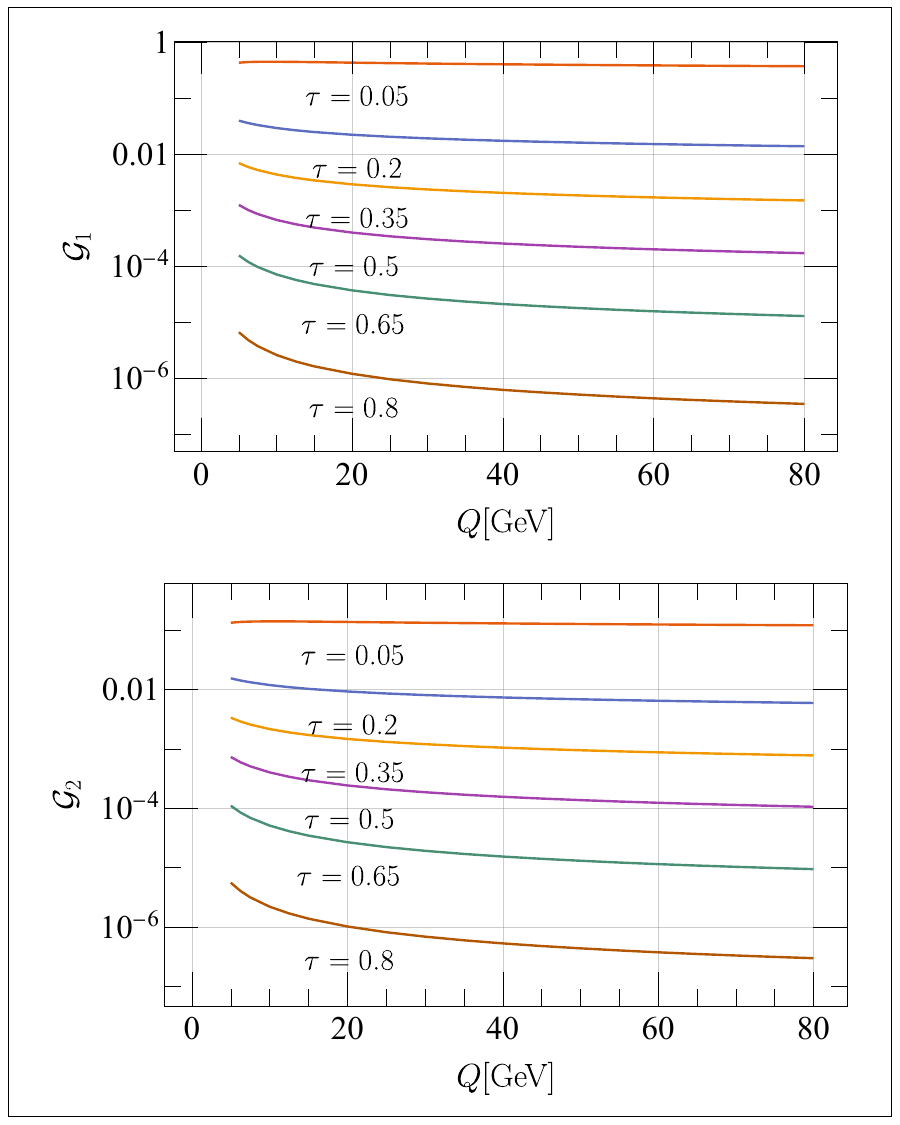}
        \caption{The polarized HSFs $\mathcal{G}_i$ at NNLO as functions of $Q$ for representative values of $\tau$, which are given underneath the respective curves.
        All scales are set equal with $\muF=\muA=\muR=Q$.}
        \label{fig:PlotNNLOFunctionOfQFullGridPol}
    \end{figure}

In a similar vein, Figs. \ref{fig:PlotNNLOFunctionOfQFullGrid} and \ref{fig:PlotNNLOFunctionOfQFullGridPol} show the unpolarized and polarized NNLO structure functions, respectively, as functions of $Q$ for six representative equidistant values of $\tau = 0.05,0.2, 0.35, 0.5, 0.65, 0.8$, again with all scales set equal.
We observe that the $Q$-dependence is rather flat, which is reminiscent of (approximate) Bjorken scaling in inclusive DIS.
All structure functions decrease monotonically with increasing $Q$, with the $Q$-dependence becoming more pronounced for increasing values of $\tau$.\\

\begin{figure*}
    \centering
    \includegraphics[width=\textwidth]{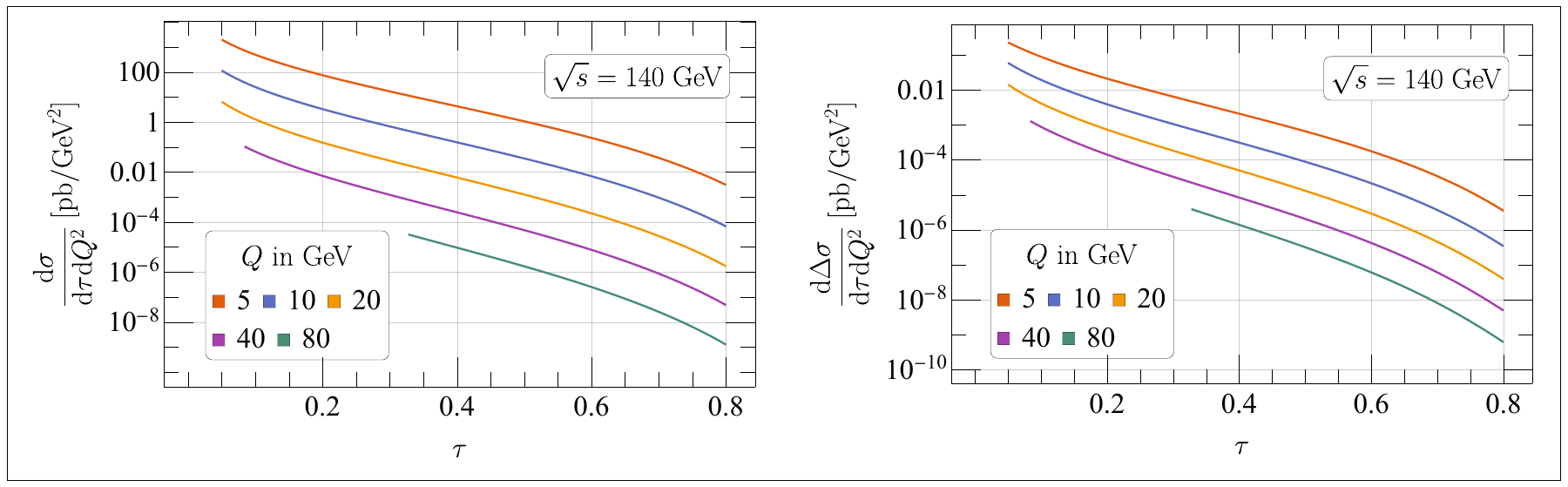}
    \caption{The unpolarized (left panel) and polarized (right panel) cross sections at NNLO as functions of $\tau$ for representative values of $Q$,
    using $\sqrt{s} = \unit[140]{GeV}$.
    All scales are set equal with $\muF=\muA=\muR=Q$.
    }
    \label{fig:PlotSigmaAtDifferentScalesFullGridUnpolAndPol}
\end{figure*}

Having considered the individual structure functions in some detail, we finally turn towards the complete differential cross sections.
Figure~\ref{fig:PlotSigmaAtDifferentScalesFullGridUnpolAndPol} shows the unpolarized and polarized cross sections according to Eqs.~\eqref{eq: d sigma dtau} and \eqref{eq: d Delta sigma dtau} at NNLO as functions of $\tau$ for representative values of $Q=\unit[5,10,20,40,80]{GeV}$.
For these plots, we again set all scales equal and use $\alpha\approx 1/137$.
As the cross sections shown here depend on $s$, the cut $\tau\geq Q^2/s$ becomes relevant.
We set $\sqrt{s}=\unit[140]{GeV}$, which corresponds to the highest energy expected at the EIC.
For these kinematics, the cut $\tau \geq Q^2/s$ restricts the curves plotted at $Q=\unit[40]{GeV}$ and $Q=\unit[80]{GeV}$ to $\tau \gtrsim 0.082$ and $\tau \gtrsim 0.327$, respectively.
For lower values of $Q$, the plotted cross sections are cut off by the lowest $\tau$ that can be reached using the BDSSV22 FFs. 
Similarly to the individual structure functions, the complete cross sections decrease with increasing $Q$.\\

\begin{figure}
    \centering
    \includegraphics[width=0.5\textwidth]{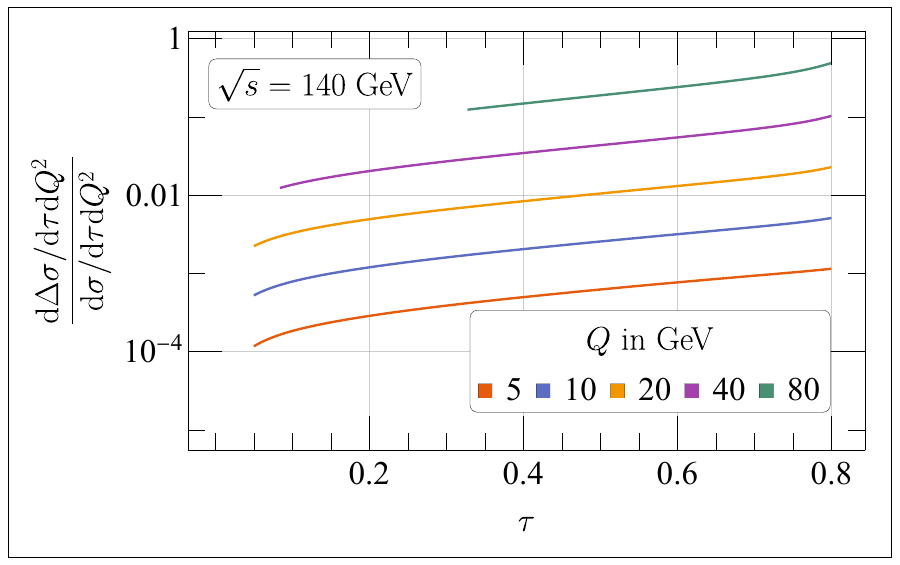}
    \caption{The longitudinal double-spin cross-section asymmetry $(\dx^2 \Delta \sigma/\dx\tau \dx Q^2)/(\dx^2\sigma / \dx\tau \dx Q^2)$ at NNLO as a function of $\tau$ for representative values of $Q$, at $\sqrt{s} = \unit[140]{GeV}$.
    All scales are set equal with $\muF=\muA=\muR=Q$.}
    \label{fig:PlotSigmaAsymmetryAtDifferentScales}
\end{figure}

Lastly, Figure~\ref{fig:PlotSigmaAsymmetryAtDifferentScales} shows the longitudinal double-spin cross-section asymmetry $(\dx^2 \Delta \sigma/\dx\tau \dx Q^2)/(\dx^2\sigma / \dx\tau \dx Q^2)$ at NNLO as a function of $\tau$ for representative values of $Q = \unit[5,10,20,40,80]{GeV}$ at $\sqrt{s} = \unit[140]{GeV}$.
While the qualitative shape is similar across the different $Q$ values, the asymmetry grows strongly with increasing $Q$.
Positive throughout the considered kinematic range, the asymmetry increases monotonically with $\tau$, indicating that the longitudinally polarized cross section becomes increasingly important relative to the unpolarized one for larger $\tau$. This is again to be associated with dominance of the threshold logarithms at large $\tau$, which have identical
structure in the unpolarized and the polarized cases.

\section{Conclusion}\label{sec:Conclusion}
We have presented the first comprehensive perturbative treatment of SIDIS differential in $\tau$, which may be viewed as a crossed analog of the most inclusive versions of the DY and DIA processes. 
We first derived the $\tau$-differential cross sections for both unpolarized and longitudinally polarized incoming particles in terms of {\it hadronizing structure functions}, providing the corresponding factorization formulas convoluting the hard-scattering coefficients with (polarized) PDFs and FFs.
We then took the NNLO results differential in $\xhat$ and $\zhat$ given in Refs.~\cite{Bonino:2024qbh,Bonino:2024wgg} and integrated them to obtain the new $\tauhat$-dependent coefficient functions up to NNLO.

The NNLO coefficients were organized into threshold distributions, NLP threshold contributions, additional contributions from scale logarithms, and a remainder function that vanishes at threshold.
The complete LO, NLO, and NNLO coefficient functions are given in \texttt{Mathematica}-readable ancillary files attached to the \texttt{arXiv} submission of this article.
There, the NNLO remainder functions are given both in numerically interpolated form and in terms of one-fold parametric integrals, which allows for convenient numerical evaluation while also providing a starting point for future analytic investigations.

To date, no experiment has published an analysis of SIDIS data with $\tau$ as an observable. We hope that our study will encourage existing SIDIS experiments to revisit their data in terms of 
$\tau$, thereby providing a first experimental exploration of the hadronizing structure functions introduced in this work. 
As we have shown, the future EIC, with its wide kinematic coverage and high precision, will offer unique opportunities for a systematic investigation of these structure functions and their scaling properties. We observed good perturbative stability of our SIDIS observable for EIC kinematics. 

On the theoretical side, one can imagine several extensions of the present study. These include the generalization to charged-current SIDIS and to 
transverse-momentum-dependent observables, as well as an investigation of the small-$\tau$ region, where the dynamics associated with small $x$ and small $z$ become intertwined and where also
contributions from target fragmentation may become relevant. Further interesting directions concern the exploration of momentum sum rules relating 
hadronizing structure functions to inclusive DIS structure functions, and possible connections to energy flow observables and energy-energy correlators in DIS.

\begin{acknowledgments}
We thank Markus Löchner for providing the updated ancillary file from Ref.~\cite{Bonino:2024wgg} before publication.
Additionally, we are grateful to Ignacio Borsa for converting the NLO BDSSV22 fragmentation functions to LHAPDF format.
We thank Ignacio Borsa and Fabian Wunder for helpful comments and discussions.
ChatGPT 6.1-Sol and 6-Astra  (OpenAI) were used for literature research and polishing the manuscript.
J. H. is grateful to the Landesgraduiertenförderung Baden-Württemberg for supporting her research.
This work was supported by Deutsche Forschungsgemeinschaft (DFG) through the Research Unit FOR 2926 (Project No. 409651613).
\end{acknowledgments}

\section*{Data Availability}
The data used to calculate the $\tauhat$-dependent coefficient functions are publicly available \cite{Bonino:2024qbh, Bonino:2024wgg}.
The ancillary files containing the results are openly available within the \texttt{arXiv} submission of this article.

%
%
\appendix

\section*{Appendix: Dealing with distributions}\label{app:Dealing with distributions}
\setcounter{equation}{0}
\renewcommand{\theequation}{A\arabic{equation}}
This appendix outlines the handling of delta and plus distributions in $x$ and $z$ when calculating the coefficient functions in $\tau$.
Note that we drop the hat on the partonic variables in favor of a more streamlined notation.\\

To obtain the $\tau$-dependent coefficient functions, we integrate the coefficient functions differential in $x$ and $z$ as indicated by Eqs.~\eqref{eq: C0(tau) from C(x,z)}-\eqref{eq: C2(tau) from C(x,z)} and Eq.~\eqref{eq: CDelta(tau) from CDelta(x,z)}, schematically
    \begin{align}
        C\!\left(\tau \right)  = \int_0^1\!\dx x\! \int_0^1\dx\! z\; \delta(\tau - x\, z)\, 
		\frac{ C\!\left(x,z \right) }{x^i}\,,
        \label{eq: C(tau) from C(x,z) schematically}
    \end{align}
where $i=0,1,2$ depending on the coefficient.
The coefficient functions $C(x,z)$ contain delta and plus distributions in $x$ and $z$, $\delta(1-x)$, $\delta(1-z)$, $\plusdist{n}{x}$,  and $\plusdist{n}{z}$, where as usual, the plus distributions are defined through their integral against a test function $g(x)$ that is regular for $x \rightarrow 1$,
	\begin{align}
		&\int_0^1\dx x\, g(x) \plusdist{n}{x} 
		\nonumber \\
		\equiv\, &\int_0^1\dx x\, \frac{\left[ g(x) - g(1)\right] \ln^n(1-x)}{1-x} \,.
	\end{align}		
Of course, the delta distributions set the corresponding variable in their prefactors to 1.
For plus distributions, we remove the distribution-variable dependence of the prefactor by writing
	\begin{align}
		\plusdist{n}{x} f(x) \,&=\, \plusdist{n}{x} f(1) 
		\nonumber \\
		&+\, \frac{\ln^n(1-x)}{1-x} \left( f(x) - f(1) \right) .
        \label{eq: PlusDistributions_remove_variable_prefactor}
	\end{align}	
	
Integrating single distributions as indicated by Eq.~\eqref{eq: C(tau) from C(x,z) schematically} will not produce any distributions in $\tau$.
In all cases except for products of one plus distribution in $x$ and one plus distribution in $z$, the integration is straightforward to perform using the delta distributions present in the integrand.
Products of plus distributions require more careful treatment when integrating to obtain $C(\tau)$, as discussed below.
For ease of reference, all replacement rules linking the original distributions in $C(x,z)$ to the resulting terms in $C(\tau)$ are collected in Table~\ref{tab:distribution replacement rules} below.\\
	\begin{table*}
		\caption{\label{tab:distribution replacement rules}Replacement rules for distributions.
            The left column lists terms in the weighted integrands $K^i(x,z) = x^{-i}\, C(x,z)$ of Eq.~\eqref{eq: C(tau) from C(x,z) schematically}, and the right column gives their contributions to $C(\tau)$.
            Before applying these rules, use Eq.~\eqref{eq: PlusDistributions_remove_variable_prefactor} to separate the endpoint value of a plus-distribution prefactor from its regular remainder.
            The function $f(z)$ is regular for $z\rightarrow 1$.
            As the projection onto $\tau=xz$ is symmetric under $x\leftrightarrow z$, the same rules apply with the roles of $x$ and $z$ exchanged in the left column.
            Thus, for a distribution in $z$ multiplying a regular function of $x$, the function $f(x)$ entering the rule includes the weight $x^{-i}$.
            Note that the hats on the partonic variables are dropped for a more streamlined notation.}
        \vspace{0.5\baselineskip}
		\begin{ruledtabular}
		{\renewcommand{\arraystretch}{2.5}
		\begin{tabular}{ll}
			Distributions in $K^i(x,z)$ & Resulting terms in $C^i(\tau) = \int_0^1\dx x\int_0^1\dx z\; \delta(\tau - x\, z)\, K^i(x,z)\,$, where $K^i(x,z) = x^{-i}\, C(x,z)$
			\\
			\hline
			$\delta(1-x)\, f(z)$ & $f(\tau)$
			\\
			$\plusdist{n}{x} f(z)$ & $\int_\tau^1\dx x\, \frac{\ln^n(1-x)}{1-x} \left[\frac{f\!\left(\frac{\tau}{x}\right)}{x} - f(\tau) \right] +\, f(\tau) \frac{\ln^{n+1}(1-\tau)}{n+1}$
			\\
			$\delta(1-x)\, \delta(1-z)$ & $\delta(1-\tau)$
			\\
			$\delta(1-x)\plusdist{n}{z}$ & $\plusdist{n}{\tau}$
			\\
			$\plusdistZero{x} \plusdistZero{z}$ & $ 2 \plusdistOne{\tau} \,-\, \frac{\pi^2}{6} \delta(1-\tau) \,-\, \frac{\ln(\tau)}{1-\tau} $
			\\
			$\plusdistZero{x} \plusdistOne{z}$ & $\frac{3}{2} \plusdist{2}{\tau} -\, \frac{\pi^2}{6} \plusdistZero{\tau} +\, \zeta_3\, \delta(1-\tau)\,-\, \frac{\ln(\tau) \ln(1-\tau)}{1-\tau} $
            \\
			$\plusdistZero{x} \plusdist{2}{z}$ &
			$\frac{4}{3} \plusdist{3}{\tau} -\, \frac{\pi^2}{3} \plusdistOne{\tau} +\,
			2\zeta_3 \plusdistZero{\tau} -\, \frac{\pi^4}{45}\, \delta(1-\tau) \,-\, \frac{\ln(\tau) \ln^2(1-\tau)}{1-\tau}$
			\\
			$\plusdistOne{x} \plusdistOne{z}$ & 
			$\plusdist{3}{\tau} -\, \frac{\pi^2}{3} \plusdistOne{\tau} +\, 2\zeta_3 \plusdistZero{\tau} -\, \frac{\pi^4}{360} \delta(1-\tau) \,+\, \frac{2\Li{3}{\tau} \,-\, \Li{2}{\tau} \ln(\tau)  \,-\, 2\zeta_3 \,-\, \ln(\tau)\ln^2(1-\tau)}{1-\tau} $
		\end{tabular}}
		\end{ruledtabular}
	\end{table*}

To derive replacement rules for products of plus distributions, which will lead to distributions in $\tau$, we investigate their behavior upon integration against a test function $g(\tau)$ that is regular for $\tau \rightarrow 1$.
That is, we consider
	\begin{align}
		\mathcal{I}_{++}^{mn} \,\equiv& \int_0^1\dx\tau\, g(\tau) \int_0^1\dx x \int_0^1\dx z\; \delta(\tau - xz)
		\nonumber \\
		&\times \plusdist{m}{x} \plusdist{n}{z}
		\nonumber \\
		=\, & \int_0^1\dx\tau \left( g(\tau) - g(1) \right) \int_0^1\dx x \int_0^1\dx z\; \delta(\tau - xz)
		\nonumber\\
		&\times \plusdist{m}{x} \plusdist{n}{z} \,.
		\label{eq: Double plusdist step 1}
	\end{align}
Note that we subtracted $g(1)$ in the second step.
For this term, the $\tau$-integral can be evaluated using the delta distribution.
Subsequently applying the definition of the plus distribution, we see that the subtracted term does not actually yield a contribution.

Next, we split the integration domain into $z<x$ and $x<z$ and relabel $x\leftrightarrow z$ in the second domain, so that the integration is performed over  $0\leq x\leq 1$ and  $0 \leq z \leq x$,
	\begin{align}
		\mathcal{I}_{++}^{mn}  \,=& \int_0^1\dx\tau \left( g(\tau) - g(1) \right) \int_0^1\dx x \int_0^x\dx z\; \delta(\tau - 	xz)
		\nonumber \\
		&\times \left[ \plusdist{m}{x} \plusdist{n}{z} \right.
		\nonumber \\
		&\hphantom{\times} \left. + \plusdist{n}{x} \plusdist{m}{z} \right] .
		\label{eq: Double plusdist step 2}
	\end{align}
	
To make the integration boundaries independent of $x$, it is convenient to use the notation introduced in Ref.~\cite{Knuth1992notes}, where for a logical statement $\mathfrak{L}$,
	\begin{align}
		\left[\mathfrak{L}\right] \,\equiv\,
			\begin{cases}
				1 & \text{if } \mathfrak{L} \text{ is true}
				\\
				0 & \text{if } \mathfrak{L} \text{ is false} .
			\end{cases}
	\end{align}
Thus, the integration in Eq.~\eqref{eq: Double plusdist step 2} can be written as
	\begin{align}
		&\int_0^1\dx\tau \int_0^1\dx x \int_0^x\dx z\; \delta(\tau - xz) 
		\nonumber \\
		=&  \int \dx\tau\, \dx x\, \dx z\; \delta(\tau-xz)
        \nonumber \\
		&\times \left[0 \leq \tau \leq 1\right] \left[0 \leq x \leq 1\right]\left[ 0 \leq z \leq x\right] .
	\end{align}
We can now conveniently manipulate the product of logical statements, which streamlines the manipulation of the integration boundaries. 
With the abbreviation
	\begin{align}
		\mathcal{A} \equiv \delta(\tau-xz) \left[0 \leq \tau \leq 1\right] \left[0 \leq x \leq 1\right] ,
	\end{align}
we have
	\begin{align}
		& \mathcal{A}\, \left[ 0 \leq z \leq x\right]
        \nonumber \\
        =\, &\mathcal{A} \left[ 0 \leq z^2 \leq xz = \tau\right]
		\nonumber \\
		=\, &\mathcal{A}\left[ 0 \leq z \leq \sqrt{\tau} \right] \left[\tau = xz \leq x \sqrt{\tau}\right]
		\nonumber \\
		=\, & \delta(\tau-xz) \left[0 \leq \tau \leq 1\right] \left[ \sqrt{\tau} \leq x \leq 1\right] \left[ 0 \leq z \leq \sqrt{\tau} \right] .
	\end{align}
Using this and the definition of the plus distribution in $z$, Eq.~\eqref{eq: Double plusdist step 2} becomes
	\begin{align}
		\mathcal{I}_{++}^{mn} \,=&\, \int_0^1\dx\tau \left( g(\tau) - g(1) \right) \int_0^1 \dx x \int_0^1\dx z\; \Theta(x-\sqrt{\tau})
		\nonumber \\
		&\times \left[ \delta(\tau - xz) \Theta(\sqrt{\tau} - z) \,-\, \delta(\tau - x) \Theta(\sqrt{\tau} - 1) \right]
        \nonumber \\
        &\times \left[ \plusdist{m}{x} \frac{\ln^n(1-z)}{1-z} \,+\,  m\leftrightarrow n \right] ,
	\end{align}
where the second term on the second line does not contribute due to $g(\tau) - g(1)$ vanishing for $\tau = 1$.

Next, we perform the $z$-integration using the delta distribution, so that
	\begin{align}
		\mathcal{I}_{++}^{mn} \,=&\, \int_0^1 \dx\tau \left( g(\tau) - g(1) \right) \int_0^1\dx x\, \frac{\Theta(x-\sqrt{\tau}) }{x-\tau}
		\nonumber \\
		&\times \left[ \plusdist{m}{x} \ln^n(1-\tau/x) \,+\,  m\leftrightarrow n \right] .
		\label{eq: Double plusdist step 3}
	\end{align}
With the definition of the plus distribution, the remaining $x$-integrals are of the form
	\begin{align}
		&\int_0^1\dx x\, \frac{\Theta(x-\sqrt{\tau}) }{x-\tau} \plusdist{m}{x} \ln^n(1-\tau/x)
		\nonumber \\
		\,=\, &
		\int_{\sqrt{\tau}}^1 \dx x\, \frac{\ln^m(1-x)}{1-x} \left[ \frac{\ln^n(1-\tau/x)}{x-\tau} \,-\, \frac{\ln^n(1-\tau)}{1-\tau} \right]
		\nonumber \\
		&-\, \frac{\ln^n(1-\tau)}{1-\tau} \int_0^{\sqrt{\tau}}\dx x\, \frac{\ln^m(1-x)}{1-x} \,.
	\end{align}
The second integral appearing here is easily evaluated.
To simplify the denominator of the first term in the first integral, we perform a partial fraction decomposition.
Thus, Eq.~\eqref{eq: Double plusdist step 3} becomes
	\begin{align}
		\mathcal{I}_{++}^{mn} \,=&\, \int_0^1 \dx\tau\, \frac{g(\tau) - g(1)}{1-\tau}
		\left[ I_{mn} \,+\, J_{mn} \vphantom{\frac{\ln^{m+1}\!\left(\frac{1-\tau}{1+\sqrt{\tau}}\right)}{m+1}} \right.
		\nonumber \\
		&\left. +\, \ln^n(1-\tau) \frac{\ln^{m+1}\!\left(\frac{1-\tau}{1+\sqrt{\tau}}\right)}{m+1}
		\,+\, m \leftrightarrow n \right],
		\label{eq: Double plusdist I J}
	\end{align}
where we abbreviated
	\begin{align}
		I_{mn} \,\equiv&\, \int_{\sqrt{\tau}}^1 \dx x\, \frac{\ln^m(1-x)}{1-x} \left[ \ln^n(1-\tau/x) \,-\, \ln^n(1-\tau) \right], \nonumber
        \\
		J_{mn} \,\equiv&\, \int_{\sqrt{\tau}}^1 \dx x\, \frac{\ln^m(1-x) \, \ln^n(1-\tau/x)}{x-\tau} \,.
	\end{align}
	
These remaining integrals can be traced back to the \textit{double Nielsen polylogarithms} defined in Eq.~(F.1) of Ref.~\cite{Lyubovitskij:2021ges},
	\begin{align}
		& S_{n,p_1,p_2}(x,y) \,\equiv\, \frac{(-1)^{n+p_1+p_2-1}}{(n-1)! p_1! p_2!}
		\nonumber \\
		&\times \int_0^1 \frac{\dx t}{t}\, \ln^{n-1}(t) \, \ln^{p_1}(1-xt)\, \ln^{p_2}(1-yt) \,.
		\label{eq: Double Nielsen PolyLog}
	\end{align}
Substituting $x=1-(1-\sqrt{\tau})x'$ and pulling the logarithms apart with the binomial theorem, the first of these integrals becomes
	\begin{align}
		I_{mn} \,=&\, \sum_{i=0}^m \sum_{j=1}^n \sum_{k=0}^j (-1)^{i+j+k} \frac{m!}{(m-i)!} \frac{n!}{(n-j)!}
		\nonumber \\
		&\times\, \ln^{m-i}\!\left(\frac{1-\tau}{1+\sqrt{\tau}}\right) \ln^{n-j}(1-\tau)
		\nonumber \\
		&\times\, S_{i+1,j-k,k}\!\left(\frac{1}{1+\sqrt{\tau}},\, 1-\sqrt{\tau} \right).
	\end{align}
To evaluate the second integral $J_{mn}$, we first substitute $x=(1-\tau)x'+\tau$ and pull the resulting logarithms apart with the binomial theorem, which leads to
    \begin{align}
        J_{mn} \,=&\, \underbrace{\sum_{i=0}^m \sum_{j=0}^n}_{i+j\neq0} \binom{m}{i} \binom{n}{j} (-1)^j \log^{m-i}(1-\tau)
        \nonumber \\
        &\times\, \int_{\frac{\sqrt{\tau}}{1+\sqrt{\tau}}}^1 \frac{\dx x'}{x'} \ln^{n-j}\!\left(\frac{1-\tau}{\tau}x' \right) \ln^i(1-x')
        \nonumber \\
        &\hphantom{\times\, } \times\, \ln^j\!\left(1+\frac{1-\tau}{\tau}x'\right)
        \nonumber \\
        &+\, \ln^m(1-\tau) \int_{\frac{\sqrt{\tau}}{1+\sqrt{\tau}}}^1\frac{\dx x'}{x'} \, \ln^n\!\left(\frac{1-\tau}{\tau} x' \right) .
    \end{align}

The last line of this equation can be elementarily integrated.
To evaluate the first integral appearing here, we split it into two parts by writing
    \begin{align}
        \int_{\frac{\sqrt{\tau}}{1+\sqrt{\tau}}}^1 \dx x' = \int_0^1 \dx x' - \int_0^{\frac{\sqrt{\tau}}{1+\sqrt{\tau}}} \dx x'\,,
    \end{align}
The boundaries of the second integral thus created become independent of $\tau$ by substituting $x' = \tilde{x} \frac{\sqrt{\tau}}{1+\sqrt{\tau}}$.
Applying the binomial theorem once more, the remaining integrals can be traced back to the double Nielsen polylogarithms defined in Eq.~\eqref{eq: Double Nielsen PolyLog}.
Thus, the integral $J_{mn}$ is given by
\begin{widetext}
	\begin{align}
		J_{mn} \,=&\, \underbrace{\sum_{i=0}^m \sum_{j=0}^n}_{i+j\neq 0} \sum_{k=0}^{n-j} (-1)^{k+i} \frac{m!}{(m-i)!} \frac{n!}{(n-j-k)!} \ln^{m-i}(1-\tau) 
		\nonumber \\
		&\times \left\lbrace \ln^{n-j-k}\!\left(\frac{1-\tau}{\tau}\right) S_{k+1, i, j}\!\left(1,\, -\frac{1-\tau}{\tau} \right) -\, \ln^{n-j-k}\!\left(\frac{1-\tau}{\sqrt{\tau}(1+\sqrt{\tau})}\right) 
		S_{k+1, i,j}\!\left(\frac{\sqrt{\tau}}{1+\sqrt{\tau}},\, -\frac{1-\tau}{\sqrt{\tau}(1+\sqrt{\tau})} \right) \right\rbrace
		\nonumber \\
		& +\, \frac{\ln^m(1-\tau)}{n+1} \left[ \ln^{n+1}\left(\frac{1-\tau}{\tau} \right) -\, \ln^{n+1}\left(\frac{1-\tau}{\sqrt{\tau}(1+\sqrt{\tau})} \right)  \right] .
	\end{align}
\end{widetext}

Note that the appearing double Nielsen polylogarithms are finite in the limit $\tau \rightarrow 1$, so that the divergent behavior is fully contained in powers of $\ln(1-\tau)$.
Thus, inserting $I_{mn}$ and $J_{mn}$ into Eq.~\eqref{eq: Double plusdist I J} leads to an expression of the form
	\begin{equation}
		\mathcal{I}_{++}^{mn} \,=\, \int_0^1\dx\tau\, \frac{g(\tau) - g(1)}{1-\tau} \sum_k f_k(\tau) \ln^k(1-\tau),
        \label{eq: f_k Definition}
	\end{equation}
where $f_k(\tau)$ is regular for $\tau\rightarrow 1$. Adding and subtracting $f_k(1)$, and also dropping the integral against the test function $g(\tau)$, we find that integrating the product of two plus distributions in $x$ and $z$ schematically gives
	\begin{align}
		&\int_0^1\dx x \int_0^1\dx z\; \delta(\tau - xz) \plusdist{m}{x} \plusdist{n}{z} 
		\nonumber \\
		&=\, \sum_k \left[ f_k(1) \plusdist{k}{\tau} \right.
		\nonumber \\
		&\phantom{=} \left. + \frac{f_k(\tau) - f_k(1)}{1-\tau}\ln^k(1-\tau) \right.
		\nonumber \\
		&\phantom{=} \left.\vphantom{\plusdist{k}{\tau}} -\, \delta(1-\tau) \int_0^1\!\dx\tau'\, \frac{f_k(\tau') - f_k(1)}{1-\tau'}\ln^k(1-\tau') \right] .
        \label{eq: schematic tau-distributions from f_k}
	\end{align}
Comparing Eqs.~\eqref{eq: Double plusdist I J} and \eqref{eq: f_k Definition}, we see that
    \begin{align}
        \sum_k & f_k(\tau) \ln^k(1-\tau) \,=\, \left[ I_{mn} \,+\, J_{mn} \vphantom{\frac{\ln^{m+1}\!\left(\frac{1-\tau}{1+\sqrt{\tau}}\right)}{m+1}} \right.
		\nonumber \\
		&\left. +\, \ln^n(1-\tau) \frac{\ln^{m+1}\!\left(\frac{1-\tau}{1+\sqrt{\tau}}\right)}{m+1}
		\,+\, m \leftrightarrow n \right].
    \end{align}
With this, we can identify $f_k$ to extract the resulting distributions in $\tau$ according to Eq.~\eqref{eq: schematic tau-distributions from f_k}.

For SIDIS at NNLO, we specifically need the cases where $m+n\leq 2$.
To extract the distributions in these cases, we use \texttt{Mathematica}.
Parts of the encountered expressions can be significantly reduced in complexity by differentiating with respect to $\tau$, simplifying the derivative, and re-integrating.
In case one of the indices $p_i$ vanishes, the double Nielsen polylogarithms $S_{n,p_1,p_2}$ reduce to regular Nielsen polylogarithms, which are implemented in \texttt{Mathematica} and automatically written in terms of polylogarithms and logarithms.
For $m+n\leq 2$, the only true double Nielsen polylogarithm we encounter is $S_{1,1,1}$, which can be expressed in terms of regular polylogarithms and logarithms by evaluating the integral from Eq.~\eqref{eq: Double Nielsen PolyLog}.
The integrations needed for the delta distribution terms are performed using a mixture of \texttt{Integrate} from \texttt{Mathematica} and of \texttt{GIntegrate} defined in $\texttt{PolyLogTools}$ \cite{Duhr:2019tlz}.
As mentioned above, the replacement rules obtained in this way are given in Table \ref{tab:distribution replacement rules}.

%
%
\bibliography{SIDIS_differential_in_tau-final.bib}

\end{document}